\pdfoutput=1
\documentclass[aps,prx,twocolumn,superscriptaddress,floatfix,nofootinbib]{revtex4-2}
\usepackage{amsmath,amssymb,bm}
\usepackage{graphicx}
\graphicspath{{figures/}}
\usepackage{booktabs}
\usepackage{hyperref}
\usepackage{xcolor}
\usepackage{tikz}
\usetikzlibrary{arrows.meta,patterns}
\makeatletter
\global\let\blx@pkgloaded@natbib\@empty

\let\textcite\relax

\makeatother
\usepackage[backend=biber,sorting=none,style=numeric,giveninits=true,maxbibnames=10,minbibnames=10]{biblatex}
\renewbibmacro{in:}{\ifentrytype{article}{}{\printtext{\bibstring{in}\intitlepunct}}}

\defbibheading{bibliography}[\refname]{\section*{#1}}
\makeatletter
\auto@bib@empty
\long\def\rvtx@enddocument@patch@end#1#2\clearpage#3\endgroup#4\deadcycles{%
  \def\do@check@aux{#3\endgroup#4}%
#1%
  \@checkend{#2}%
  \clear@document
  \check@aux
  \deadcycles
}
\makeatother
\definecolor{fR}{HTML}{D62728}\definecolor{fB}{HTML}{1F77B4}\definecolor{fO}{HTML}{E08E0B}
\definecolor{fSLM}{HTML}{4A90C8}\definecolor{fAOD}{HTML}{E6550D}\definecolor{fPlane}{HTML}{D9D9D9}\definecolor{fBand}{gray}{0.93}
\definecolor{fPsiP}{HTML}{CC050F}\definecolor{fPsiN}{HTML}{0542B8}\definecolor{fVD}{HTML}{293852}\definecolor{fVL}{HTML}{DBE3ED}\definecolor{fTer}{HTML}{8D9DB2}
\definecolor{fPsiZ}{HTML}{E6E6E8}\definecolor{pS4}{HTML}{BC3587}\definecolor{pA}{HTML}{4903A0}\definecolor{pB}{HTML}{9613A1}\definecolor{pC}{HTML}{D04D73}\definecolor{pD}{HTML}{F58B47}\definecolor{pE}{HTML}{FBD724}
\tikzset{gly/.style={baseline=-0.6ex},
  dash12/.style={dash pattern=on 3pt off 1.5pt}, dot12/.style={dash pattern=on 1.333pt off 1.333pt},
  thr12/.style={dash pattern=on 2.25pt off 1pt,line width=0.6pt}, fine12/.style={dash pattern=on 1.714pt off 1.714pt},
  dash14/.style={dash pattern=on 2.6pt off 1.2pt}, dot14/.style={dash pattern=on 1.556pt off 1.556pt},
  atom12/.style={line width=1.1pt,dash pattern=on 4pt off 2pt,preaction={draw,black!85,line width=1.7pt,dash pattern=on 4pt off 2pt}}}
\DeclareRobustCommand{\mkF}[1]{\draw[line width=0.5pt,draw=#1,fill=#1](0,0)circle(0.25em);}

\DeclareRobustCommand{\gl}[1][black]{\tikz[gly]\draw[line width=0.9pt,#1](0,0)--(12pt,0);}

\DeclareRobustCommand{\gmf}[1]{\tikz[gly]{\mkF{#1}}}

\DeclareRobustCommand{\gvl}[1][black]{\kern0.12em\tikz[baseline=0pt]\draw[line width=1pt,#1](0,-0.1em)--(0,0.72em);\kern0.12em}
\DeclareRobustCommand{\gpatch}[1]{\tikz[gly]\fill[#1](0,-0.3em)rectangle(0.9em,0.4em);}
\DeclareRobustCommand{\gband}{\tikz[gly]\filldraw[fill=fBand,draw=black!30,line width=0.25pt](0,-0.3em)rectangle(12pt,0.4em);}
\DeclareRobustCommand{\gring}[1][black]{\tikz[gly]\draw[line width=0.6pt,#1](0,0.05em)circle(0.38em);}

\DeclareRobustCommand{\gdarrow}[1][black!80]{\tikz[gly]\draw[{Stealth[length=0.4em]}-{Stealth[length=0.4em]},line width=0.6pt,#1](0,0)--(15pt,0);}
\DeclareRobustCommand{\garrow}[1][black]{\tikz[gly]\draw[-{Stealth[length=0.45em]},line width=0.9pt,#1](0,0)--(12pt,0);}

\DeclareRobustCommand{\gtime}[1]{\kern0.1em\tikz[baseline=0pt]{\draw[line width=0.6pt,#1!55](0,-0.12em)--(0,0.42em);\fill[#1](0,0.40em)--(0.26em,0.82em)--(-0.26em,0.82em)--cycle;}\kern0.1em}
\DeclareRobustCommand{\gslate}{\tikz[gly]\shade[left color=fVD,right color=fVL](0,-0.3em)rectangle(12pt,0.4em);}

\DeclareRobustCommand{\ggrad}{\tikz[gly]{\foreach \c [count=\i] in {pA,pB,pC,pD,pE}{\draw[line width=1.4pt,\c](2.4pt*\i-2.4pt,0)--(2.4pt*\i,0);}}}
\newcommand{\avg}[1]{\left\langle #1\right\rangle_G}
\newcommand{\dd}{\mathrm d}

\begin{document}
\title{Modeling fast three-dimensional tweezer transport\\ of neutral atoms with Hagedorn wave packets}
\author{Jackson C. Turner}
\affiliation{Harmoniqs, Brooklyn, New York, USA}

\date{\today}

\begin{abstract}
Neutral-atom processors reconfigure their qubits by moving atoms with optical tweezers. Computation clock rates are limited by atom move times, making fast atom moves essential, but the cost can be heating or atom loss. We optimize atom movement in three dimensions, expanding the Schr\"odinger equation into an efficient basis of Hagedorn wave packets, which are sufficient to counteract critical error channels missed in baseline harmonic or one-dimensional approximations. Our framework captures the ways fast moves push atoms into the anharmonic flanks of moving traps and accounts for the three-dimensional excitations caused by transfers between traps and acousto-optic lensing. We compare our approach to shortcut to adiabaticity (STA) approaches based on harmonic motion and variational (Gaussian wave packet) approaches. Our ground truth model is an efficient split-step solution of the same equation in the frame of the variational Gaussian, made feasible by a known Lie point transformation. On a one-dimensional handoff benchmark, our model achieves a $1.7\times$ speedup over the variational STA and an $8.6\times$ speedup over the harmonic STA under the same fidelity constraints. In three dimensions, with or without lensing, it achieves more than a $10\times$ speedup over both.
\end{abstract}
\maketitle
\section{Introduction}
\begin{figure}[t]
\centering
\includegraphics[width=\columnwidth]{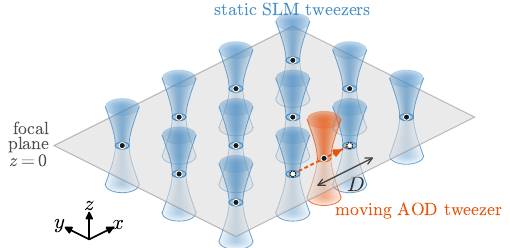}
\caption{The system (schematic, not to scale). Static tweezers from a spatial light modulator (SLM) form an array in the focal plane $z=0$, with their beams along $z$. A moving tweezer, steered by acousto-optic deflectors (AODs), picks up an atom at a source site and carries it \garrow[fAOD,dash pattern=on 2.4pt off 1.2pt]~along $x$ to a destination site a distance $D$ away; \gring[black!80,dash pattern=on 1pt off 1pt]~empty sites. Figures~\ref{fig:handoffs}, \ref{fig:controls} and~\ref{fig:move28}--\ref{fig:movefmi} show moves along this line.}
\label{fig:array}
\end{figure}

\begin{figure*}[t]
\centering
\includegraphics[width=\textwidth]{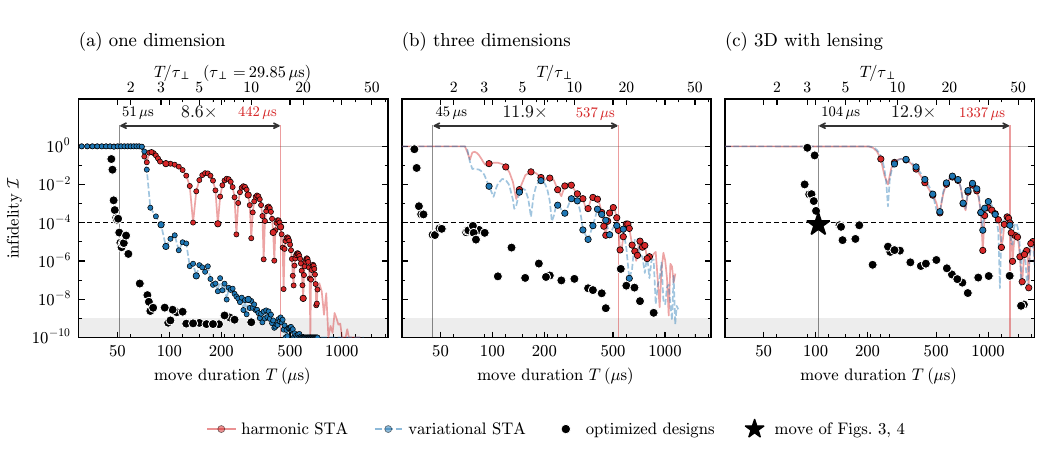}
\caption{Optimized moves against shortcuts to adiabaticity (STA): infidelity $\mathcal I$ against move duration $T$ in (a)~1D, (b)~3D and (c)~3D with acousto-optic lensing. The STAs are Hagedorn-model scans (lines) with checks (dots) in the frame PDE, a grid solution of the Schr\"odinger equation in the frame of the variational Gaussian (Sec.~\ref{sec:verifier}); in 1D, up to $722\,\mu$s, the lines are laboratory-frame grid scans and the dots their points. Below $88$ and $74\,\mu$s (harmonic and variational STA) the curves show the shortest STA we computed, played faster. The optimized designs are shown at their frame-PDE value (App.~\ref{app:conv}). \gdarrow~From the shortest optimized design with $\mathcal I\le10^{-4}$ to the duration from which the harmonic STA stays below $10^{-4}$, labeled with their ratio (Table~\ref{tab:headline}). \gl[thr12]~The level $\mathcal I=10^{-4}$. \gband~Below the numerical resolution.}
\label{fig:headline}
\end{figure*}

Reconfigurable connectivity makes neutral-atom arrays a leading platform for fault-tolerant quantum computation~\cite{bluvstein2022,bluvstein2024,reichardt2025faulttolerantquantumcomputationneutral}. Fast, low-heating rearrangement with optical tweezers underlies most operations of such a processor: assembling defect-free arrays from stochastically loaded ones~\cite{barredo2016,endres2016}, bringing arbitrary pairs of atoms together for entangling gates, moving groups of atoms between gate and storage zones, and replacing lost atoms. These moves can dominate the error budget. In a recent logical-qubit experiment, a numerical model attributes $66\%$ of the logical error rate of a circuit at zero hold time to transport, almost all of it atom loss~\cite{thompson2025}. Moves slow enough to avoid loss and heating~\cite{bluvstein2022,thompson2025} lengthen circuits and expose them to other errors.

These experiments measure atom survival~\cite{bluvstein2022,thompson2025,manetsch2025}. We design for a stricter quantity, the probability $F$ that the atom ends in the motional ground state of the destination. The quantity $1-F$ then counts excitation as well as loss and limits the heating that builds up over repeated moves. Excitation matters beyond loss: an atom that moves or oscillates in its trap sees Doppler shifts and fluctuations of the laser intensity and of the Rydberg interaction, which lower the fidelity of the gates that follow~\cite{deleseleuc2018,saffman2016}.

Reconfiguration also makes non-local quantum error-correcting codes possible, in particular \emph{quantum low-density parity-check} (qLDPC) codes, which encode more logical qubits per physical qubit than local codes such as the surface code~\cite{Viszlai_2026,Breuckmann_2021}. Co-designing qLDPC codes with atom movement~\cite{xu2024,Viszlai_2026}, including high-rate codes for neutral-atom processors~\cite{bhardwaj2026highrateqldpcprocessors}, makes the speed of atom moves a design parameter.

Current devices move atoms with crossed acousto-optic deflectors (AODs), which constrain moves to grid-based schemes; emerging fast spatial light modulators (SLMs)~\cite{wei2026,deters2026ultrafasthighresolutionspatial} allow arbitrary, non-grid patterns of moves. With either device, faster moves need controls that limit heating. A moving AOD tweezer is also lensed~\cite{dickson1972,thompson2025,manetsch2025}: sweeping the drive frequency turns the deflector into a cylindrical lens that shifts the focus along the beam axis in proportion to the tweezer velocity. Ref.~\cite{thompson2025} includes this effect in modeling the transport survival measured on a $^{171}$Yb processor.

Shortcuts to adiabaticity (STA)~\cite{gueryodelin2019,chen2010,torrontegui2011,torrontegui2013,zhang2015,zhang2016,hauck2021a,hauck2026} have been developed to reduce atom loss, heating and transport time. Quantum optimal control~\cite{koch2022}, with frameworks developed mostly for gate pulse design~\cite{trowbridge2023}, has been applied to atom transport as well~\cite{pagano2024,cicali2024,morandi2025}, including a demonstration of time-optimal transport in an optical lattice~\cite{lam2021}, and to ion transport~\cite{furst2014}. Optimal control is only as good as its model. In the laboratory frame, a grid solution of the time-dependent Schr\"odinger equation (TDSE) by split-step (Strang) propagation~\cite{strang1968} must resolve the carrier wavelength $2\pi\hbar/|\bm p|$ of the atom, moving with momentum $\bm p$, over the whole move. Reduced or analytic models are therefore often used instead. These models break down in fast transport, where anharmonic, three-dimensional and lensing effects matter (Fig.~\ref{fig:headline} and Sec.~\ref{sec:results}).

Hagedorn wave packets~\cite{hagedorn1980,hagedorn1998} capture these effects efficiently. They are an $L^2$-complete orthonormal set of Gaussians modulated by polynomials, with the Gaussian moving, breathing and tilting with the Galilean-boosted wave packet of the atom. Truncated, they give a Galerkin method for semiclassical Schr\"odinger equations~\cite{lasser2020} and splitting integrators for them~\cite{faou2009}. These methods are used in chemical physics~\cite{vanicek2025,issa2025}, as are variational multiconfigurational Gaussians~\cite{richings2015}. To our knowledge Hagedorn wave packets have not been used to design tweezer transport, which has mostly been modeled in one dimension, where a split-step grid is cheap. Lensing has been modeled with classical atom trajectories~\cite{thompson2025,lu2026} and can be compensated with additional acousto-optic lenses~\cite{lu2026,guo2025}. Without such optics, the controls of the move must handle it. In three dimensions, about two hundred Hagedorn functions describe a move that a laboratory-frame grid needs millions of points to resolve (Sec.~\ref{sec:accuracy}).

Our benchmark is the one-dimensional \emph{handoff} of Cicali et al.~\cite{cicali2024}, which we carry to three dimensions and lensing: a $^{39}$K atom is transferred from a static well into a moving tweezer, carried $D=7\,\mu$m and released into a second static well (Fig.~\ref{fig:array}). Their shortcut to adiabaticity, the \emph{harmonic STA}, expands the potential to second order about the center of the moving tweezer and inverse-engineers the controls with Lewis--Riesenfeld invariants~\cite{lewisriesenfeld1969}. It is exact in that harmonic model at any duration, so what it misses is the anharmonicity of the wells.

We instead take the force and curvature of the trap at the atom, averaged over its wave packet; the Gaussian that moves under these averages is the variational Gaussian~\cite{heller1976,coalson1990,lasser2020}. Neutral-atom transport is typically semiclassical, with the wave packet much narrower than the trap (Sec.~\ref{sec:semiclassical}), so this Gaussian carries most of the dynamics. The variational Gaussian is the lowest Hagedorn function. The truncated Hagedorn expansion about it is our design model, the Hagedorn model, which in 3D includes the axial motion and the lensing. This model draws heavily on the Hagedorn wave-packet method~\cite{faou2009,lasser2020} and on its combination with the Gaussian wave-packet transform~\cite{miao2023}. Here the basis is carried by the variational rather than the classical Gaussian (variational dynamics of a single Hagedorn function are derived in Ref.~\cite{ohsawa2018}).

In a harmonic trap the variational Gaussian is the classical one, and its Hagedorn functions are, up to phases, the eigenstates of the Lewis--Riesenfeld invariant~\cite{lewisriesenfeld1969,torrontegui2011} on which the harmonic STA is built. The Hagedorn model carries that basis over to the anharmonic trap. Unlike enhanced STA~\cite{whitty2020,hauck2021a}, which corrects a harmonic STA perturbatively, it keeps the full anharmonic remainder and converges as the basis is enlarged.

We compare four designs that build on each other.
\begin{enumerate}\setlength{\itemsep}{0pt}\setlength{\parsep}{0pt}\setlength{\topsep}{2pt}
\item the \emph{harmonic STA} of Ref.~\cite{cicali2024}, from the harmonic expansion about the tweezer: a 1D design, which we reproduce and evaluate in 1D, 3D and 3D with lensing, with their split of the move into capture, transport and release (a quarter, a half and a quarter);
\item the \emph{variational STA}, the variational inverse engineering of Ref.~\cite{li2022} applied to the Gaussian wells of the handoff, which inverts the variational Gaussian for a prescribed center and width (App.~\ref{app:vsta}): a 1D design, evaluated in 1D, 3D and 3D with lensing;
\item the \emph{first-mode inverse}, new here, which carries this inversion to 3D: a few control coefficients are solved for so that the Gaussian, the lowest Hagedorn function, lands at rest in the destination well (Sec.~\ref{sec:fmi}). Designed and evaluated in 3D and 3D with lensing; in 1D it coincides with the variational STA;
\item the \emph{optimized design}, new here, optimized in the Hagedorn model, which also controls the higher Hagedorn functions, or modes (Sec.~\ref{sec:sch}): designed and evaluated in 1D, 3D and 3D with lensing.
\end{enumerate}
Neither STA controls the axial motion, through which lensing acts (Sec.~\ref{sec:mainlens}). The variational STA and the first-mode inverse steer only the Gaussian; the optimized design also controls the higher modes.

Each design is checked against the full TDSE, solved by Strang splitting on a grid in the frame of the Gaussian. This frame is reached by a Galilean boost and a time-dependent scaling (the latter as in Refs.~\cite{castin1996,kagan1996}). This transformed partial differential equation, the \emph{frame PDE}, needs only $72$ points per axis (Sec.~\ref{sec:verifier}). The frame map is a known construction, a variant of the Gaussian wave-packet transform~\cite{russo2013,russo2014}, and the frame PDE is a second discretization of the same Hamiltonian that checks the model's basis truncation and quadrature.

\emph{Contributions.} This paper makes four contributions.
\begin{itemize}\setlength{\itemsep}{0pt}\setlength{\parsep}{0pt}\setlength{\topsep}{2pt}
\item We build a Hagedorn model of three-dimensional tweezer transport with lensing, on the variational Gaussian.
\item We introduce the first-mode inverse, which carries variational inverse engineering to 3D.
\item We design fast moves in the Hagedorn model, verify each against the full TDSE in the frame PDE, and make them public~\cite{zenodo_data}.
\item We show what limits the shortcuts on the benchmark. Shortcuts designed in 1D lengthen in 3D, where the variational STA loses most of its advantage, because their capture and release ramps excite breathing along the beam axis. Lensing lengthens them further. Models of reduced dimension misjudge optimized 3D designs (Sec.~\ref{sec:accuracy}).
\end{itemize}

Earlier transport designs~\cite{cicali2024,pagano2024,morandi2025,hauck2021a,lam2021,zhang2015} used one-dimensional, harmonic or perturbatively anharmonic models.

On the benchmark, each effect that a design leaves out costs speed (Fig.~\ref{fig:headline} and Table~\ref{tab:headline}). We compare the move durations needed to stay below an infidelity $\mathcal I=1-F=10^{-4}$, checked in the frame PDE, and give ratios to the harmonic STA. In 1D, the harmonic STA needs $442\,\mu$s, the variational STA $90\,\mu$s ($4.9$ times shorter) and the optimized design $51\,\mu$s ($8.6$ times). In 3D, the two STAs need $537$ and $478\,\mu$s, the first-mode inverse $107\,\mu$s ($5.0$ times) and the optimized design $45\,\mu$s ($11.9$ times). With lensing, both STAs need $1337\,\mu$s and the optimized design $104\,\mu$s ($12.9$ times), for a lens that follows the tweezer velocity instantly (Sec.~\ref{sec:mainlens}). Against the durations at which the harmonic STA first reaches $10^{-4}$, the optimized designs are $3.7$ to $9.8$ times shorter.

\begin{figure*}[t]
\centering
\includegraphics[width=\textwidth]{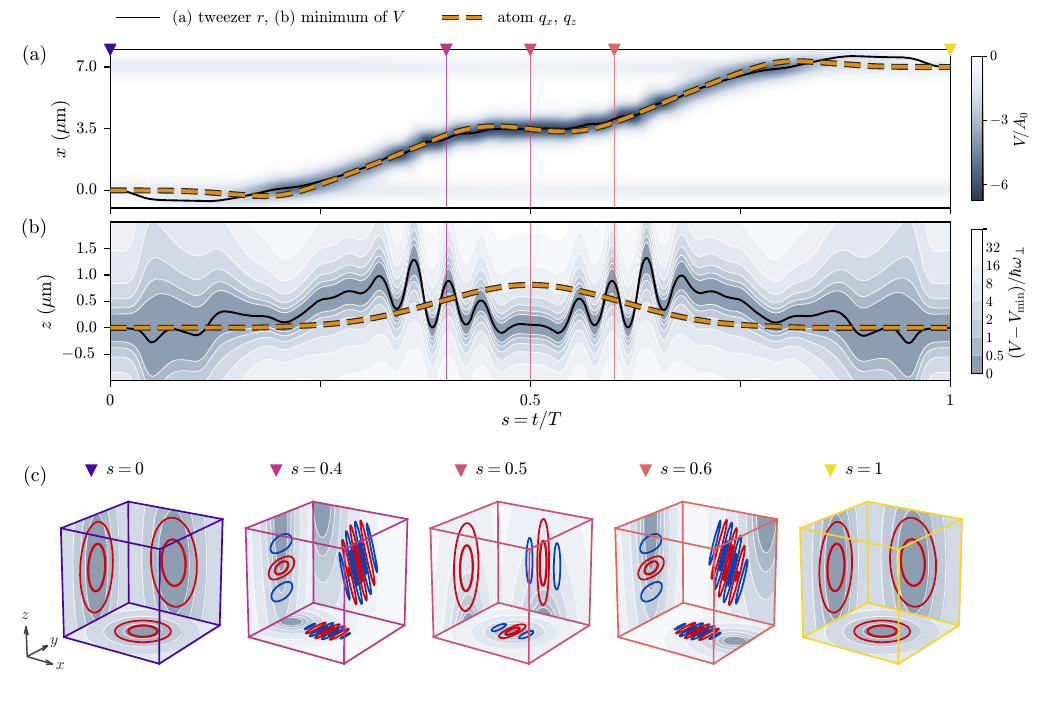}
\caption{The optimized lensed move: $D=7\,\mu$m in $T=104\,\mu$s ($3.47$ transverse periods of the static well), with $\mathcal I_{\rm PDE}=8.12\times10^{-5}$.
(a)~The potential $V/A_0$ along $x$ through the atom center against $s=t/T$, with the tweezer position $r$ and the atom center $q_x$; the static wells are the faint bands at $x=0$ and $D$. \gtime{pC}~The times shown in (c).
(b)~The potential above its minimum along the beam axis ($x=r$, $y=0$), in bands at $\tfrac12,1,2,\dots,32\,\hbar\omega_\perp$ ($\omega_\perp$: transverse frequency of the static well), with that minimum $z_{\rm min}$ and the atom center $q_z$.
(c)~The atom at those times on sections through its center, $y=0$ (right wall), $x=q_x$ (left) and $z=q_z$ (floor) of a $520$\,nm cube, over the potential in the bands of (b): contours of ${\rm Re}\,\psi$ at $\pm0.35$ and $\pm0.75$ of its maximum, \gl[fPsiP]~positive and \gl[fPsiN]~negative, with $\psi$ real at the center. The fringes show the packet momentum $\bm p$, with wavelength $2\pi\hbar/|\bm p|$.}
\label{fig:handoffs}
\end{figure*}

\begin{figure}[t]
\centering
\includegraphics[width=\columnwidth]{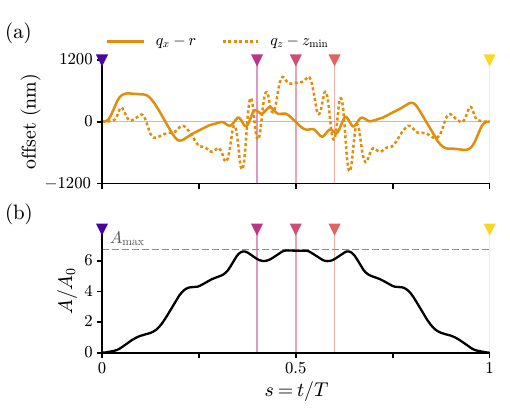}
\caption{Controls of the move of Fig.~\ref{fig:handoffs}.
(a)~Offsets of the atom center from the trap, $q_x-r$ along the move and $q_z-z_{\rm min}$ along the beam axis, with $z_{\rm min}$ of Fig.~\ref{fig:handoffs}(b).
(b)~Tweezer amplitude and its bound $A_{\max}$.
\gtime{pC}~The times of Fig.~\ref{fig:handoffs}(c).}
\label{fig:controls}
\end{figure}

Figure~\ref{fig:handoffs} shows the optimized lensed design, a $7\,\mu$m move in $104\,\mu$s, with $\mathcal I_{\rm PDE}=8.12\times10^{-5}$ in the frame PDE. The atom rises by up to $0.81\,\mu$m along the beam axis and returns near the focal plane by release. Figure~\ref{fig:controls} shows the controls of this design.

Section~\ref{sec:problem} defines the handoff and the benchmark. Section~\ref{sec:method} presents the models: the variational Gaussian, the first-mode inverse, the Hagedorn model and the frame PDE. Section~\ref{sec:results} gives the results in 1D, in 3D and with lensing, and the accuracy and cost of the model. Section~\ref{sec:conclusion} concludes. The appendices derive the variational STA, report the numerical checks and show further designs.

\section{Handoff and benchmark}
\label{sec:problem}
\subsection{Problem}
\label{sec:problemdef}
A moving tweezer, steered by an AOD, picks up an atom from a static site at $\bm x=\bm 0$ and releases it into a second site at $\bm x=\bm D=D\hat{\bm x}$~\cite{thompson2025,manetsch2025}. The sites of the array lie in the focal plane, the $x$--$y$ plane (Fig.~\ref{fig:array}), and $z$ is the beam (optical) axis; we call $z$ axial and $x$, $y$ transverse. The move runs along $x$, so the potential is even in $y$ and the atom stays at $y=0$; in 1D we keep the line $y=z=0$ through the trap centers. The atom obeys
\begin{equation}
i\hbar\,\partial_t\psi=\hat H(t)\psi,\qquad \hat H(t)=\frac{\hat{\bm p}^2}{2m}+V(\hat{\bm x},t).
\label{eq:hamiltonian}
\end{equation}
The potential is the sum of the moving AOD beam and the two static SLM beams at the source and the destination (we neglect the other sites of the array),
\begin{equation}
V(\bm x,t)=V_{\rm AOD}(\bm x,t)+V_{\rm SLM}(\bm x;\bm 0)+V_{\rm SLM}(\bm x;\bm D).
\label{eq:potential}
\end{equation}
We model all three as paraxial Gaussian beams, an approximation for the tightly focused static beams (Sec.~\ref{sec:params}). The moving beam, centered at the tweezer position $\bm r(t)$ with amplitude $A(t)$, is lensed: sweeping the drive frequency turns the deflector into a cylindrical lens, whose focus moves along $z$ with the tweezer velocity~\cite{dickson1972,thompson2025,manetsch2025},
\begin{equation}
\begin{gathered}
V_{\rm AOD}(\bm x,t)=-\frac{A(t)}{\sqrt{\ell_x\ell_y}}\exp\!\Big[-\frac{2(x-r_x)^2}{w_m^2\ell_x}-\frac{2(y-r_y)^2}{w_m^2\ell_y}\Big],\\
\ell_i(z,t)=1+\left(\frac{z-z_{f,i}(t)}{z_{Rm}}\right)^{\!2},\qquad z_{f,i}=z_{Rm}\,\kappa\,\dot r_i,
\end{gathered}
\label{eq:beam0}
\end{equation}
with $w_m$ and $z_{Rm}$ the $1/e^2$ radius and Rayleigh range of the moving beam and $\kappa$ its lensing constant (below). The static beams, of amplitude $A_0$, are
\begin{equation}
\begin{gathered}
V_{\rm SLM}(\bm x;\bm x_c)=-\frac{A_0}{\ell_0(z)}\exp\!\left[-\frac{2}{w_s^2}\,\frac{|\bm x_\perp-\bm x_c|^2}{\ell_0(z)}\right],\\
\ell_0(z)=1+\frac{z^2}{z_{Rs}^2},
\end{gathered}
\label{eq:slm}
\end{equation}
with $\bm x_\perp=(x,y)$ and $\bm x_c\in\{\bm 0,\bm D\}$. Here $w_s$ and $z_{Rs}$ are the $1/e^2$ radius and Rayleigh range of the static beams; the two radii and the two Rayleigh ranges are in Table~\ref{tab:bench}. The tweezer is steered by the $x$ deflector of a crossed-AOD pair, so for moves along $x$ only $z_f\equiv z_{f,x}$ shifts, and we write $r\equiv r_x$. The lensing constant $\kappa=\tau_{\rm AOD}/w_m$ (Sec.~\ref{sec:params}) is zero for an unlensed beam. With $\kappa\neq0$ the moving beam is astigmatic: in the focal plane its spot is stretched along $x$, and its depth reduced, by $\sqrt{1+(\kappa\dot r)^2}$. On the beam axis the trap minimum moves to $z_f/2$ (Fig.~\ref{fig:lenstrap}). The controls $r(t)$ and $A(t)$, $0\le t\le T$ for a move of duration $T$, start and end at rest with the tweezer off,
\begin{equation}
\begin{gathered}
r(0)=0,\quad r(T)=D,\quad \dot r=\ddot r=0\ \text{at}\ t\in\{0,T\},\\
A(0)=A(T)=0,\\
0\le A(t)\le A_{\max},\qquad -\tfrac{D}{2}\le r(t)\le\tfrac{3D}{2}.
\end{gathered}
\label{eq:bcs}
\end{equation}
The atom starts in the ground state $g_0$ of the source well, and the figure of merit is the overlap with the destination ground state $g_D$,
\begin{equation}
F[r,A;T]=\big|\langle g_D\,|\,\psi(T)\rangle\big|^2\in[0,1],
\label{eq:fidelity}
\end{equation}
or the infidelity $\mathcal I=1-F$. A quoted value carries a subscript for its source: $\mathcal I_{\rm PDE}$ from the frame PDE of Sec.~\ref{sec:verifier}, or $\mathcal I_{\rm H}$ from the Hagedorn model of Sec.~\ref{sec:sch}. A superscript gives its setting: $^{\rm 1D}$, $^{\rm 3D}$, or $^{{\rm 3D},\kappa}$ with lensing. A bare $\mathcal I$ is generic where the setting is clear. The Hagedorn model and the frame PDE each compute $g_0$ and $g_D$: the model as the lowest eigenvector of the static Hamiltonian in its basis, the frame PDE as the lowest eigenstate on its grid, found by preconditioned Rayleigh--Ritz iteration. We solve
\begin{equation}
\max_{r,A}F[r,A;T]
\label{eq:oc}
\end{equation}
at fixed $T$, subject to Eqs.~\eqref{eq:hamiltonian}--\eqref{eq:bcs}. The designs are optimized in the Hagedorn model of Sec.~\ref{sec:sch} and checked in the frame PDE of Sec.~\ref{sec:verifier}. The optimization method is not described here. We do not claim the designs are optimal. They are a proof of concept that a Gaussian-based model is accurate enough to design fast moves with, and other optimizers or formulations may shorten them further.

\subsection{Benchmark}
\label{sec:params}
\label{sec:semiclassical}
The parameters are those of Cicali et al.~\cite{cicali2024} (Table~\ref{tab:bench}). They add a waiting stage after the move, a fifth of their total time, and quote the maximum of $\mathcal I$ over it. With the tweezer off the target is an eigenstate of the Hamiltonian, so $\mathcal I$ does not change during the wait. We quote move durations, which are $0.8$ times their total times.

A \emph{threshold} is the shortest duration from which a method gives $\mathcal I\le10^{-4}$. The STAs are closed-form designs, one for each $T$, whose infidelity oscillates with $T$: they dip below $10^{-4}$ in narrow windows of $T$, the magic time windows of Ref.~\cite{cicali2024}, before they stay below it (Fig.~\ref{fig:headline}). Their threshold is the duration from which they give $\mathcal I\le10^{-4}$ at every scanned duration. The scans use steps of $6$ to $24\,\mu$s near the thresholds (one to four quarter periods $\tau_\perp/4$ of the total time $T/0.8$) and run to at least $1.1$\,ms ($1.9$\,ms with lensing). The STA thresholds are therefore resolved only to the scan step. We also quote where the STAs first reach $10^{-4}$.

We quote durations rounded to the nearest microsecond and compute ratios from the unrounded durations, which are in the data deposit~\cite{zenodo_data}. For the first-mode inverse and the optimized designs, the threshold is the shortest duration at which we obtained a design with $\mathcal I\le10^{-4}$, an upper bound on the minimum duration.

The trap is semiclassical. Measure length in $w$, energy in $A$ and time in $2/\omega$, where $w$ and $A$ are the $1/e^2$ radius and amplitude of a Gaussian well and $\omega=(2/w)\sqrt{A/m}$ is its transverse harmonic frequency. Equation~\eqref{eq:hamiltonian} then reads
\begin{equation}
i\varepsilon\,\partial_{\tilde t}\psi=-\frac{\varepsilon^2}{2}\tilde\Delta\psi+v\psi,\qquad
\varepsilon=\frac{\hbar}{w\sqrt{mA}}=\frac{\hbar\omega}{2A},
\label{eq:eps}
\end{equation}
with $v=V/A$. So $\varepsilon$ is an effective Planck constant: the ratio of the zero-point energy $\hbar\omega/2$ to the well depth $A$. The density of the harmonic ground state has standard deviation $\sigma_x=w\sqrt\varepsilon/2$ (Table~\ref{tab:bench}).
On the benchmark $\varepsilon=3.2\times10^{-2}$ in the static well and $9.1\times10^{-3}$ in the tweezer at $A_{\max}$, so the packet is a tenth to a twentieth as wide as the trap. Compared with the tweezers of Refs.~\cite{pagano2024,hwang2024,thompson2025} ($^{88}$Sr, $w=0.5\,\mu$m, $1$~mK; $^{87}$Rb, $1.0\,\mu$m, $0.8$~mK; $^{171}$Yb, $37\,\mu$K at $30$~kHz), with $\varepsilon=4.7\times10^{-3}$, $2.6\times10^{-3}$ and $1.9\times10^{-2}$, the benchmark's static well has the largest $\varepsilon$, which makes it the hardest of them for a Gaussian-based model.

\emph{Parameters added for 3D and lensing.} The benchmark does not fix the Rayleigh ranges or the lensing. We take paraxial $z_R=\pi w^2/\lambda$ at the $1064$~nm wavelength of Ref.~\cite{steinert2023}. For the lens we take the acoustic lens time $\tau_{\rm AOD}=3\,\mu$s, which reproduces the simulated and measured transport survival of the $^{171}$Yb setup of Ref.~\cite{thompson2025} [its Extended Data Fig.~2(b)], where no value is quoted. This lens time sets $\kappa=\tau_{\rm AOD}/w_m$~\cite[Eq.~(S1)]{thompson2025} (Table~\ref{tab:bench}). The lensed results therefore show the effect at a representative strength; they do not predict a specific apparatus. The paraxial model is itself an estimate, as are its parameters $z_{Rs}$ and $\omega_z$.

\emph{Assumptions.} We neglect gravity. It shifts the trap minimum by $(9.8\,{\rm m\,s^{-2}})/\omega_z^2\approx1.9$\,nm if the beams are vertical and by $(9.8\,{\rm m\,s^{-2}})/\omega_\perp^2\approx0.2$\,nm if they are horizontal, against packet widths of $63$ to $109$\,nm. We add the AOD and SLM intensities in Eq.~\eqref{eq:potential}, assuming that their interference averages out. It does so when the beams differ in frequency by the acoustic drive frequency, tens of MHz, far faster than the motion. The atom has a single internal state: state-dependent light shifts and photon scattering are not modeled.

\section{Models}
\label{sec:method}
We build the models in order of completeness. The variational Gaussian follows the center and width of the atom and gives the variational STA (Sec.~\ref{sec:gauss}) and the first-mode inverse (Sec.~\ref{sec:fmi}); the Hagedorn model adds the higher modes and is the model we optimize (Sec.~\ref{sec:sch}); and the frame PDE solves the full TDSE to check the Hagedorn model (Sec.~\ref{sec:verifier}).

\begin{table}[t]
\caption{Benchmark parameters ($\hbar=1$, $\mu$m, $\mu$s): from Ref.~\cite{cicali2024} (top; $w$ is twice the Gaussian width of their potentials), our additions for 3D and lensing (middle), and derived quantities (bottom).}
\label{tab:bench}
\begin{ruledtabular}
\begin{tabular}{llr}
Symbol & Meaning & Value\\
\hline
$m$ & $^{39}$K mass & $613.52\,\mu{\rm s}\,\mu{\rm m}^{-2}$\\
$A_0/2\pi\hbar$ & static amplitude & $0.53$ MHz\\
$w_s$, $w_m$ & beam radii & $0.70$, $0.94\,\mu$m\\
$A_{\max}/2\pi\hbar$ & tweezer amplitude bound & $3.57$ MHz\\
$D$ & distance & $7\,\mu$m\\
\hline
$z_{Rs}$, $z_{Rm}$ & Rayleigh ranges & $1.45$, $2.61\,\mu$m\\
$\tau_{\rm AOD}$ & acoustic lens time & $3.0\,\mu$s\\
$\kappa$ & lensing, $\tau_{\rm AOD}/w_m$ & $3.2\,\mu{\rm s}\,\mu{\rm m}^{-1}$\\
\hline
$\omega_\perp/2\pi$, $\tau_\perp$ & static frequency, period & $33.50$ kHz, $29.85\,\mu$s\\
$\omega_z/2\pi$ & static axial frequency & $11.44$ kHz\\
$\sigma_x$, $\sigma_z$ & harmonic ground widths & $62.2$, $106.5$ nm\\
$\varepsilon$ & static, moving at $A_{\max}$ & $0.032$, $0.0091$\\
\end{tabular}
\end{ruledtabular}
\end{table}

\subsection{The variational Gaussian}
\label{sec:gauss}
The harmonic STA takes the force and curvature of the trap at the tweezer center. We take them at the atom, averaged over its wave packet. This is clearest in one dimension. Approximate the wave function by a Gaussian $\varphi_0$ whose density $|\varphi_0|^2$ has center $q$ and standard deviation $\sigma$, and write $\avg{G}=\int G(x)\,|\varphi_0(x)|^2\,\dd x$ for an average over that density. Restricting the state to Gaussians in the time-dependent variational principle~\cite{heller1976,coalson1990,lasser2020} gives
\begin{equation}
m\ddot q=-\avg{V'},\qquad \ddot\sigma=\frac{\hbar^2}{4m^2\sigma^3}-\frac{\avg{V''}}{m}\,\sigma .
\label{eq:gauss1d}
\end{equation}
The center obeys Newton's equation with the averaged force. The width obeys an Ermakov equation, in which quantum spreading, the $\hbar^2$ term, balances the averaged curvature. The potential need not be quadratic: $V$ enters these equations only through its packet averages. Appendix~\ref{app:vsta} evaluates them in closed form for Gaussian wells, where averaging replaces a well by a wider, shallower one.

\begin{figure*}[t]
\centering
\includegraphics[width=\textwidth]{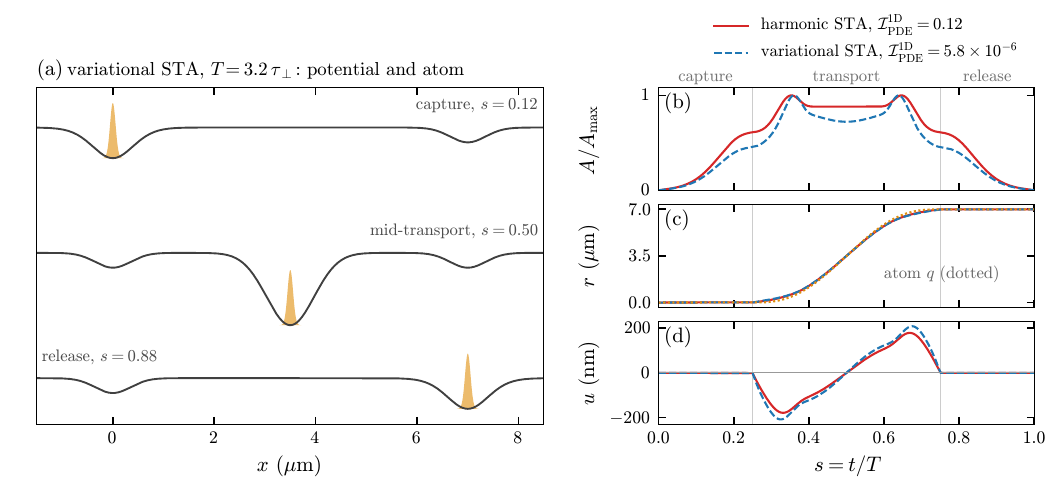}
\caption{The 1D benchmark handoff at $T=96\,\mu$s: harmonic and variational STA, with their $\mathcal I_{\rm PDE}^{\rm 1D}$ in the legend.
(a)~Potential, offset vertically, and \gpatch{fO!60}~atom (schematic, at its design center) at capture, mid-transport and release, for the variational STA.
(b)~Tweezer amplitude.
(c)~Tweezer position $r$ and design atom center $q$.
(d)~Offset $u=q-r$ of the atom from the tweezer.
\gvl[black!40]~Boundaries of the capture, transport and release stages, at $s=\tfrac14$ and $\tfrac34$.}
\label{fig:setup}
\end{figure*}

Taking the force and curvature at the atom matters because an atom must sit off the tweezer center to be accelerated or decelerated, here by up to $0.2\,w_m$, so the force and curvature at the center are not those it feels. A packet a tenth of the trap wide also averages the potential rather than sampling it at a point. For our Gaussian wells and two controls, the tweezer position $r$ and amplitude $A$, inverting Eq.~\eqref{eq:gauss1d} for a prescribed center and width is closed form. This is the variational STA (Appendix~\ref{app:vsta}). In 1D it gives most of the speed-up over the harmonic STA [Fig.~\ref{fig:headline}(a)]. At $T=96\,\mu$s it lowers $\mathcal I_{\rm PDE}^{\rm 1D}$ from $0.12$ for the harmonic STA to $5.8\times10^{-6}$, although the two have similar controls (Fig.~\ref{fig:setup}).

In 3D the width $\sigma$ becomes a pair of complex matrices $Q$ and $P$. As matrices, they let the density tilt away from the $x$, $y$ and $z$ axes. Being complex, they also carry the quadratic phase, the momentum that grows linearly from the center as the packet breathes. In $d$ dimensions ($d=1$ or $3$) the packet is
\begin{equation}
\begin{aligned}
\varphi_0[\bm q,\bm p,Q,P](\bm x)={}&(\pi\hbar)^{-d/4}(\det Q)^{-1/2}\\
&\times\exp\Big[\tfrac{i}{2\hbar}(\bm x-\bm q)^{\!\top}PQ^{-1}(\bm x-\bm q)\\
&\qquad+\tfrac i\hbar\bm p^{\!\top}(\bm x-\bm q)\Big],
\end{aligned}
\label{eq:gaussianpacket}
\end{equation}
with center $\bm q\in\mathbb R^d$, momentum $\bm p\in\mathbb R^d$ and $Q,P\in\mathbb C^{d\times d}$ satisfying
\begin{equation}
Q^\dagger P-P^\dagger Q=2iI,\qquad Q^{\!\top}P-P^{\!\top}Q=0 .
\label{eq:symplectic}
\end{equation}
These conditions make $PQ^{-1}$ complex symmetric with imaginary part $(QQ^\dagger)^{-1}$. So $\Sigma=\tfrac\hbar2QQ^\dagger$, the covariance of $|\varphi_0|^2$, is real, symmetric and positive definite, and $PQ^{-1}=\Gamma+\tfrac{i\hbar}{2}\Sigma^{-1}$, where the real symmetric $\Gamma=\operatorname{Re}(PQ^{-1})$ sets the quadratic phase. The center obeys Hamilton's equations with the averaged force, and $Q$ and $P$ obey their linearization about it, with the averaged curvature~\cite{heller1976,coalson1990,lasser2020},
\begin{equation}
\begin{gathered}
\dot{\bm q}=\bm p/m,\qquad \dot{\bm p}=-\avg{\nabla V},\\
\dot Q=P/m,\qquad \dot P=-\avg{\nabla\nabla^{\!\top}V}\,Q ,
\end{gathered}
\label{eq:frame}
\end{equation}
where
\begin{equation}
\avg{G}=\int G(\bm x)\,|\varphi_0(\bm x)|^2\,\dd\bm x
\label{eq:avg}
\end{equation}
depends on the state through $\bm q$ and $\Sigma$. In 1D, $\sigma=\sqrt{\hbar/2}\,|Q|$, and Eq.~\eqref{eq:frame} reduces to Eq.~\eqref{eq:gauss1d}.

\subsection{The first-mode inverse}
\label{sec:fmi}
In 1D the variational STA lands the Gaussian at rest in the destination well by construction. In 3D the two controls can prescribe the center and the $x$ width, but not also the $y$ and $z$ widths, so we close the inversion of Eq.~\eqref{eq:frame} by shooting. With the controls written in a few coefficients $\bm\beta$, the Gaussian of Eq.~\eqref{eq:frame} must end at rest in the variational ground Gaussian $(\bm q_D,\bm 0,Q_D,P_D)$ of the destination well,
\begin{equation}
\bm R(\bm\beta)=\big(\bm q-\bm q_D,\ \bm p,\ PQ^{-1}-P_DQ_D^{-1}\big)\big|_{t=T}=\bm 0 .
\label{eq:shoot}
\end{equation}
Matching $PQ^{-1}=\Gamma+\tfrac{i\hbar}{2}\Sigma^{-1}$ rather than $Q$ and $P$ removes their gauge freedom, $(Q,P)\to(QU,PU)$ with $U$ unitary~\cite{lasser2020}, so $\bm R=\bm 0$ puts the Gaussian itself at rest in the destination ground Gaussian.

Without lensing, we start from the variational STA and add four coefficients that deform its prescribed $x$ width on the capture and release ramps. The $x$ conditions then hold by construction, and the four coefficients cancel the breathing along $y$ and $z$. With lensing, we start instead from the optimized $239\,\mu$s design and solve Eq.~\eqref{eq:shoot} at each $T$ with 24 coefficients. These meet the 12 real conditions in the least-norm sense. The conditions are on $q_x$, $q_z$, $p_x$, $p_z$ and the real and imaginary parts of the $xx$, $xz$, $zz$ and $yy$ entries of $PQ^{-1}$; $q_y$, $p_y$ and the $xy$ and $yz$ entries vanish by symmetry in $y$.

We call the solution the \emph{first-mode inverse} because this Gaussian is the lowest Hagedorn function $\varphi_0$ of Sec.~\ref{sec:sch}. Its infidelity lies in the higher modes. Solving Eq.~\eqref{eq:shoot} involves at most 24 coefficients and the parameters of one Gaussian, where the Hagedorn model carries hundreds of mode coefficients.

\subsection{The Hagedorn model}
\label{sec:sch}
 A single Gaussian follows the center and width of the atom, but not the change of its shape that the anharmonic wells and the lens produce. We therefore expand the state in wave packets that move with the Gaussian. The Gaussian of Eq.~\eqref{eq:frame} moves exactly as it would in the quadratic potential
\begin{equation}
\begin{aligned}
\bar U={}&\avg{V}-\tfrac12\operatorname{tr}\!\big(\avg{\nabla\nabla^{\!\top}V}\Sigma\big)+\avg{\nabla V}^{\!\top}(\bm x-\bm q)\\
&+\tfrac12(\bm x-\bm q)^{\!\top}\avg{\nabla\nabla^{\!\top}V}(\bm x-\bm q),
\end{aligned}
\label{eq:ubar}
\end{equation}
which has the same average, gradient and Hessian over $|\varphi_0|^2$ as $V$. What the Gaussian leaves out is the remainder
\begin{equation}
W=V-\bar U ,
\label{eq:W}
\end{equation}
which has zero average, gradient and Hessian over $|\varphi_0|^2$ and drives all excitation of the packet.

The Gaussian generates the Hagedorn basis $\varphi_\nu$ by raising operators~\cite{hagedorn1998,lasser2020}, and we expand the full state as
\begin{equation}
\begin{aligned}
\psi(\bm x,t)&=e^{iS/\hbar}\sum_{\nu\in\mathcal K}c_\nu(t)\,\varphi_\nu(\bm x),\\
\varphi_\nu&=\frac{(\bm{\mathcal A}^\dagger)^{\nu}}{\sqrt{\nu!}}\,\varphi_0[\bm q,\bm p,Q,P],\\
\dot S&=\frac{\bm p^2}{2m}-\avg{V}+\frac\hbar4\operatorname{tr}\!\big(Q^\dagger\avg{\nabla\nabla^{\!\top}V}Q\big),\\
i\hbar\,\dot c_\nu&=\sum_{\mu\in\mathcal K}\langle\varphi_\nu|W|\varphi_\mu\rangle\,c_\mu ,
\end{aligned}
\label{eq:model}
\end{equation}
with $(\bm q,\bm p,Q,P)$ evolving by Eq.~\eqref{eq:frame} and the remainder $W$ of Eq.~\eqref{eq:W}. Here $\nu=(\nu_x,\nu_y,\nu_z)$ is a multi-index of nonnegative integers, $|\nu|=\nu_x+\nu_y+\nu_z$ is its shell, and $\mathcal A_j^\dagger$, $j\in\{x,y,z\}$, are the components of the raising operator $\bm{\mathcal A}^\dagger$ of the Gaussian,
\begin{equation}
\begin{gathered}
\mathcal A_j^\dagger=\frac{i}{\sqrt{2\hbar}}\sum_k\big[(P^\dagger)_{jk}(x_k-q_k)-(Q^\dagger)_{jk}(\hat p_k-p_k)\big],\\
\frac{(\bm{\mathcal A}^\dagger)^\nu}{\sqrt{\nu!}}=\prod_j\frac{(\mathcal A_j^\dagger)^{\nu_j}}{\sqrt{\nu_j!}},
\end{gathered}
\label{eq:raising}
\end{equation}
with $\hat p_k=-i\hbar\,\partial_{x_k}$. By Eq.~\eqref{eq:symplectic} the raising operators commute with one another and $[\mathcal A_j,\mathcal A_k^\dagger]=\delta_{jk}$, so the order of the product does not matter, and the lowering operators $\mathcal A_j$ annihilate $\varphi_0$~\cite{hagedorn1998,lasser2020}. In 1D, for the ground state of a harmonic well of frequency $\omega$, $Q=(m\omega)^{-1/2}$ and $P=i(m\omega)^{1/2}$, and $\mathcal A^\dagger=\sqrt{m\omega/2\hbar}\,(x-q)-i(\hat p-p)/\sqrt{2\hbar m\omega}$ is the usual ladder operator. In general $Q$ and $P$ follow the packet, so the $\varphi_\nu$ are excitations of the moving packet, not of a fixed trap.

Equations~\eqref{eq:ubar}--\eqref{eq:raising} are the Hagedorn wave-packet method~\cite{faou2009,lasser2020}, exact in the untruncated basis, with the basis following the variational rather than the classical Gaussian. The global phase $S$ does not enter $F$.  Because $W$ has zero average, gradient and Hessian over $|\varphi_0|^2$, it does not couple $\varphi_0$ to itself or to shells 1 and 2, $\langle\varphi_\nu|W|\varphi_0\rangle=0$ for $|\nu|\le2$, so excitation of the Gaussian enters at the third shell. We truncate to
\begin{equation}
\mathcal K=\{\nu:\ \nu_x+\nu_z\le N_{xz},\ \nu_y\ \text{even},\ \nu_y\le2N_y-2\}.
\label{eq:modes}
\end{equation}
Here $N_y$ is the number of retained even-$y$ functions, not their maximum degree, and the total number of modes is $N=(N_{xz}+1)(N_{xz}+2)N_y/2$. The Hamiltonian preserves $y$ parity and both endpoint states are even, so this restriction is exact for moves along $x$. We label a basis $(N_{xz},N_y)$; designs use the \emph{design basis} $(10,3)$, $N=198$, and the reference basis is $(22,8)$, $N=2208$. A small population in the highest retained shell is not an error bound, but it is a useful sign that the basis represents the move well. Section~\ref{sec:accuracy} tests the cutoff directly.

The model is differentiable in the controls: every step of a simulated move, from the integration of Eq.~\eqref{eq:frame} to the exponentials of the Galerkin matrices and the final overlap, is a smooth function of $r$ and $A$.

\begin{figure*}[t]
\centering
\includegraphics[width=\textwidth]{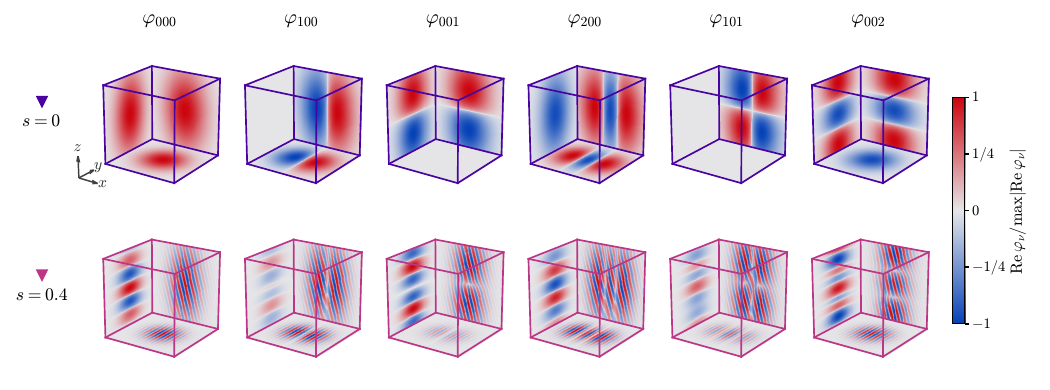}
\caption{The moving Hagedorn basis of the $143\,\mu$s lensed move, a slower variant of the move in Fig.~\ref{fig:handoffs}: ${\rm Re}\,\varphi_\nu$ for $\nu=(\nu_x,\nu_y,\nu_z)$ with $|\nu|\le2$ and $\nu_y=0$, at rest ($s=0$) and at $s=0.4$, on the sections of Fig.~\ref{fig:handoffs}(c) through the packet center, here on a $600$\,nm cube. Gray walls lie on nodal planes. Each cube is scaled to its own maximum and colored by the signed square root of ${\rm Re}\,\varphi_\nu$; $\varphi_{000}$ is real at the center. At $s=0.4$ the fringes have the wavelength $2\pi\hbar/|\bm p|=59$\,nm of the packet momentum.}
\label{fig:basis}
\end{figure*}

Figure~\ref{fig:basis} shows the lowest modes at rest and in motion. At rest they are the Hermite--Gaussians of the static well; along the lensed move they narrow, tilt in the $x$--$z$ plane and carry the momentum phase of the packet, and they return close to the static basis at the end.

\subsection{The frame PDE}
\label{sec:verifier}
The frame PDE solves the full TDSE in the frame of the same Gaussian. The change of variables combines a Galilean boost with a time-dependent scaling, as used for condensates in time-dependent traps~\cite{castin1996,kagan1996}. Transformations of this kind generate the Lie point symmetries of the free and harmonic Schr\"odinger equations~\cite{niederer1972,niederer1973}. The change of variables removes the packet's motion, its breathing and its momentum phase, so in the frame the state stays close to a fixed reference Gaussian. The grid only has to hold that Gaussian and its first few excitations: we use $72$ points per axis across $\pm11.1$ of its widths. 

The reference Gaussian is the variational ground state of the static well, the state at $t=0$, with diagonal covariance $\Sigma_0=\Sigma(0)$ (widths $63$\,nm in $x$ and $y$ and $109$\,nm in $z$, slightly wider than the harmonic widths of Table~\ref{tab:bench} because the well is anharmonic). The matrix $B(t)$ solves $\dot B=\Gamma B/m$ with $B(0)$ the identity, which keeps $B\Sigma_0B^{\!\top}=\Sigma$ because $\dot\Sigma=(\Gamma\Sigma+\Sigma\Gamma)/m$. With $\bm p=m\dot{\bm q}$, as in Eq.~\eqref{eq:frame}, the map
\begin{equation}
\begin{aligned}
\psi(\bm x,t)&=\frac{e^{i\theta}}{\sqrt{\det B}}\,\phi(\bm\xi,t),\qquad \bm x=\bm q+B\bm\xi,\\
\hbar\theta&=\bm p^{\!\top}(\bm x-\bm q)+\tfrac12(\bm x-\bm q)^{\!\top}\Gamma(\bm x-\bm q)\\
&\quad+\int_0^t\frac{\bm p^2}{2m}\,\dd t',
\end{aligned}
\label{eq:framemap}
\end{equation}
gives
\begin{equation}
\begin{gathered}
i\hbar\,\partial_t\phi=\Big[-\frac{\hbar^2}{2m}\nabla_{\bm\xi}^{\!\top}(B^{\!\top}B)^{-1}\nabla_{\bm\xi}+\tilde V\Big]\phi,\\
\tilde V=V(\bm q+B\bm\xi,t)+\dot{\bm p}^{\!\top}B\bm\xi+\tfrac m2\,\bm\xi^{\!\top}B^{\!\top}\ddot B\,\bm\xi .
\end{gathered}
\label{eq:frameTDSE}
\end{equation}
When $(\bm q,\bm p,Q,P)$ follow Eq.~\eqref{eq:frame}, the potential splits as
\begin{equation}
\tilde V=\bar U(\bm q,t)+\frac{\hbar^2}{8m}\,\bm\xi^{\!\top}\Sigma_0^{-1}(B^{\!\top}B)^{-1}\Sigma_0^{-1}\bm\xi+W(\bm q+B\bm\xi,t).
\label{eq:frame-split}
\end{equation}
The three terms are a constant, a reference oscillator whose ground state is stationary, and the remainder $W$ that the Hagedorn model expands in Eq.~\eqref{eq:model}.

The map carries each Hagedorn function to a Hermite function of the reference oscillator, up to a unitary mixing within its shell $|\nu|$ (in 1D, a phase). Projected onto these functions, Eq.~\eqref{eq:frameTDSE} reduces to the coefficient equation of Eq.~\eqref{eq:model}, up to that shell rotation and the global phase $S$. The Hagedorn model is therefore a Galerkin truncation of Eq.~\eqref{eq:frameTDSE}, and the frame PDE is its discretization on a grid. We propagate the frame PDE by Strang splitting~\cite{strang1968,feit1982} on a fast-Fourier-transform grid. The map and the Galerkin reduction are both checked numerically. In 1D the mapped Hagedorn functions match the Hermite functions, up to that phase, to $10^{-12}$. For the variational STA at $96\,\mu$s, the Galerkin solution on the first 17 Hermite functions matches the frame PDE to $3.5\times10^{-5}$ relative in $\mathcal I$. In 3D, on a lensed test move whose frame tilts in the $x$--$z$ plane, the mapped functions with $|\nu|\le2$ match to $2\times10^{-10}$. Time-step, grid and box checks in 1D and 3D are in Appendix~\ref{app:conv}.

\section{Results}
\label{sec:results}

Table~\ref{tab:headline} and Fig.~\ref{fig:headline} summarize the results. In 1D, 3D and 3D with lensing, the optimized designs are $8.6$, $11.9$ and $12.9$ times shorter than the duration from which the harmonic STA stays below $10^{-4}$. They are $3.7$, $9.8$ and $9.0$ times shorter than the duration at which the harmonic STA first reaches $10^{-4}$ ($191$, $442$ and $931\,\mu$s). The gain comes in two steps. Steering the variational Gaussian, with the variational STA in 1D and the first-mode inverse in 3D, shortens the harmonic-STA threshold $4.9$, $5.0$ and $6.2$ times; optimizing the higher modes as well shortens it a further $1.7$, $2.4$ and $2.1$ times. Most of the gain comes from where the trap is expanded, and the Hagedorn model adds about a factor of two. The frame PDE agrees with the model scans of the harmonic STA on both sides of each threshold (Table~\ref{tab:verify3d} and Ref.~\cite{zenodo_data}).

\subsection{One dimension}
\label{sec:res1d}
The harmonic STA, which takes the force and curvature at the tweezer center, stays at $\mathcal I\le10^{-4}$ from $442\,\mu$s. The variational STA, which takes them at the displaced atom and averages them over its packet, stays below $10^{-4}$ from $90\,\mu$s. Optimizing in the Hagedorn model, which also controls the higher modes, gives $51\,\mu$s [Fig.~\ref{fig:headline}(a)]. We optimized designs down to $46\,\mu$s, but none shorter than $51\,\mu$s reaches $10^{-4}$ ($1.6\times10^{-4}$ at $50\,\mu$s). The optimization finds local optima, so $51\,\mu$s is an upper bound on the 1D minimum. The 1D minimum need not lie below the 3D value of $45\,\mu$s: the trap is not separable, so the atom's spread in $y$ and $z$ changes the potential its $x$ motion feels. For example, the unlensed $84\,\mu$s design scores $4.2\times10^{-5}$ in 3D but $2.4\times10^{-4}$ on the $x$ axis alone (Table~\ref{tab:dims}).

\emph{Comparison with Ref.~\cite{cicali2024}.} Ref.~\cite{cicali2024} finds that the harmonic STA reaches $10^{-4}$ at about $18\,\tau_\perp$ of total time, a $430\,\mu$s move (our implementation stays below it from $442\,\mu$s). They also find that optimizing the harmonic STA by dressed chopped random basis (dCRAB) does not shorten this move, and that their dCRAB-optimized ramps need $28\,\tau_\perp$, a $669\,\mu$s move. They infer a numerical quantum speed limit of about $8\,\tau_\perp$ of total time, a $191\,\mu$s move, for controls that split the move into fixed capture, transport and release stages, using a criterion on the vibrational occupation after the move rather than on $\mathcal I$. The optimized 1D design reaches $\mathcal I\le10^{-4}$ in $51\,\mu$s at the same amplitude bound, so that limit belongs to their control families, not to the handoff. The optimized designs have no fixed stages; Ref.~\cite{cicali2024} suggests adapting the stage durations to shorten the move. A gradient ascent pulse engineering (GRAPE) design covers $12.6\,\mu$m in about $2.75$ trap periods~\cite{wang2026}, in a more semiclassical trap ($\varepsilon=2.7\times10^{-3}$ against $3.2\times10^{-2}$).

\subsection{Three dimensions}
\label{sec:res3d}
The axial frequency of the static trap is a third of the transverse one, so the fast capture and release ramps of a 1D design excite axial breathing: both STAs lengthen, and the variational STA loses most of its 1D advantage (Table~\ref{tab:headline}). Steering the Gaussian in 3D recovers most of it: the first-mode inverse, which only lands the Gaussian, reaches $10^{-4}$ at $107\,\mu$s, and optimizing the higher modes as well gives $45\,\mu$s (Fig.~\ref{fig:move28} shows an $84\,\mu$s design).

\emph{Force bound.} For scale, a force bound limits how short a move can be. By Ehrenfest's theorem, as in Eq.~\eqref{eq:frame}, the center of the atom accelerates with the force averaged over its wave packet, which cannot exceed the largest force of the traps. The tweezer alone pulls hardest on a point at offset $w_m/2$, with the force $2A_{\max}e^{-1/2}/w_m$. A mass accelerated at that rate over the first half of the move and decelerated over the second covers $7\,\mu$m in $24\,\mu$s ($3\,\mu$m in $16\,\mu$s). A static well can add its own largest force to the tweezer's. With both together, the time is $22\,\mu$s, so no move of the atom from rest to rest over $7\,\mu$m can be shorter than $22\,\mu$s, with or without lensing. For a Gaussian packet of width $\sigma$, averaging lowers the tweezer's largest force by the factor $w_m^2/(w_m^2+4\sigma^2)$ [Eq.~\eqref{eq:gavg-derivs}], by less than $2\%$ here. The bound leaves out capture and release, which start and end with the tweezer off, and the requirement that the atom land in the ground state; the shortest unlensed handoff therefore lies between $22$ and $45\,\mu$s.

Quantum speed limits bound evolution times through the energy of the state~\cite{margolus1998,deffner2017}, and optimal control can approach them~\cite{caneva2009}. For transport, a time-optimal limit has been measured in an optical lattice~\cite{lam2021}, and Ref.~\cite{cicali2024} estimates one for staged controls (Sec.~\ref{sec:res1d}).

\begin{table}[t]
\caption{Thresholds $T$ ($\mu$s) for $\mathcal I\le10^{-4}$ (Sec.~\ref{sec:params}), checked in the frame PDE (App.~\ref{app:conv}): for the STAs, the duration from which they stay below $10^{-4}$ (Fig.~\ref{fig:headline} shows their earlier, narrow dips); for the other designs, the shortest one found, an upper bound on the shortest possible. Speed-up: harmonic STA over optimized, from unrounded durations (Sec.~\ref{sec:params}). $^\dagger$For a lens that follows the instantaneous tweezer velocity (Sec.~\ref{sec:mainlens}).}
\label{tab:headline}
\begin{ruledtabular}
\begin{tabular}{llccc}
& steers & 1D & 3D & 3D, lensed\\
\hline
harmonic STA & center, harmonic & 442 & 537 & 1337\\
variational STA & Gaussian, 1D & 90 & 478 & 1337\\
first-mode inverse & Gaussian, 3D & -- & 107 & 214$^\dagger$\\
optimized & all modes & 51 & 45 & 104$^\dagger$\\
\hline
speed-up & & 8.6 & 11.9 & 12.9$^\dagger$\\
\end{tabular}
\end{ruledtabular}
\end{table}

\subsection{Acousto-optic lensing}
\label{sec:mainlens}
\begin{figure}[t]
\centering
\includegraphics[width=\columnwidth]{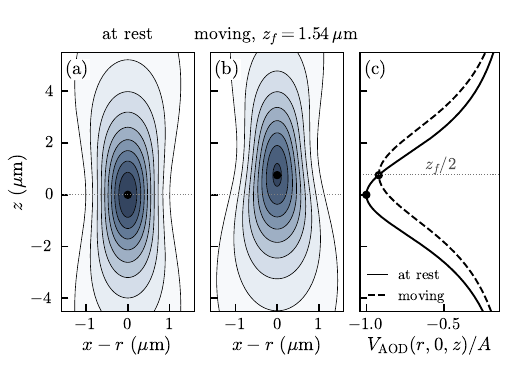}
\caption{Acousto-optic lensing of the moving trap, Eq.~\eqref{eq:beam0}.
(a),~(b)~\gslate~The tweezer potential $V_{\rm AOD}/A$ in the $x$--$z$ plane at $y=0$, at rest and at the peak tweezer speed of the $143\,\mu$s design ($z_f=1.54\,\mu$m), with \gl[line width=0.35pt]~contours from $-0.9$ to $-0.1$ in steps of $0.1$, \gmf{black}~the trap minimum and \gl[black!50,fine12]~the focal plane.
(c)~$V_{\rm AOD}/A$ on the beam axis, at rest and moving, with \gmf{black}~their minima and the height $z_f/2$. Figure~\ref{fig:handoffs}(b) follows the minimum of $V$ and the atom across the $104\,\mu$s design.}
\label{fig:lenstrap}
\end{figure}

In motion the lensed trap minimum rises to $z_f/2$ and the trap becomes shallower (Fig.~\ref{fig:lenstrap}), so the tweezer drags the atom out of the focal plane. The STAs, which do not control this axial motion, need two to three times longer than without lensing (Table~\ref{tab:headline}), and correcting them for the lensed width and depth in the focal plane (not shown) does not shorten their thresholds.

Designs that control the axial motion lose far less: lensing lengthens their thresholds by a similar factor, but by $59$ to $107\,\mu$s rather than $800$ to $860\,\mu$s. The lensed first-mode inverse reaches $10^{-4}$ at $214\,\mu$s but, in the Hagedorn model, stays below it only up to $349\,\mu$s. The optimized designs reach it at $104\,\mu$s [Fig.~\ref{fig:headline}(c)], and at every duration checked from $138$ to $1333\,\mu$s (Table~\ref{tab:verify3d}). They let the atom rise out of the focal plane, by $0.81\,\mu$m mid-move at $104\,\mu$s, and bring it back by release [Fig.~\ref{fig:handoffs}(b)].

To do so they modulate the tweezer speed. Mid-move in the $104\,\mu$s design, $\dot r$ swings between about $0$ and $0.32\,\mu$m$/\mu$s with a period of about $4\,\mu$s, so the trap minimum $z_f/2$ swings between about $0$ and $1.3\,\mu$m while the atom, following the averaged trap, rises smoothly [Fig.~\ref{fig:handoffs}(b)].

\emph{Deflector response.} This modulation period is close to $\tau_{\rm AOD}$, where the lens of Eq.~\eqref{eq:beam0}, which follows the instantaneous tweezer velocity, is least reliable: averaging $\dot r$ over $3\,\mu$s lowers the peak focal shift from $2.6$ to $1.9\,\mu$m. A moving-average model of the deflector response, applied to the drive over $3\,\mu$s, raises the $104\,\mu$s design to $3.2\times10^{-2}$ and the $214\,\mu$s first-mode inverse to $1.5\times10^{-4}$, while the harmonic STA at $1337\,\mu$s changes by less than $1\%$. Before the fast lensed designs are run on hardware, the lens needs a model with the finite acoustic fill time of the deflector, and the controls a matching bandwidth limit.

At $D=3\,\mu$m, lensed designs reach $10^{-4}$ in $76$ and $80\,\mu$s (Fig.~\ref{fig:moved3} and Table~\ref{tab:verify3d}). In the $76\,\mu$s design the tweezer briefly reverses mid-move [Fig.~\ref{fig:moved3}(c)], which flips the focal shift and lets the lifted atom slide back and drop, tracing the loop of Fig.~\ref{fig:moved3}(a).

\subsection{Accuracy and cost}
\label{sec:accuracy}
\begin{figure}[t]
\centering
\includegraphics[width=\columnwidth]{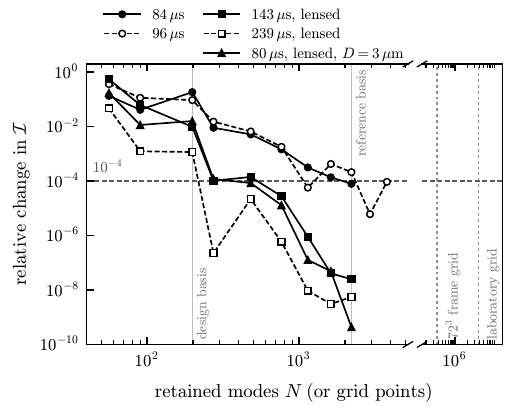}
\caption{Basis convergence of the 3D model: change in $\mathcal I_{\rm H}$ between successive cutoffs, relative to its value at the largest cutoff. Optimized designs at $D=7\,\mu$m, $84$ and $96\,\mu$s without lensing (the latter extended to 2925 and 3780 modes) and $143$ and $239\,\mu$s with it, and the lensed $80\,\mu$s design at $D=3\,\mu$m. Labeled lines mark the level $10^{-4}$, the design and reference bases and, past the break in the axis, the point counts of the $72^3$ frame grid and the laboratory grid (Sec.~\ref{sec:accuracy}).}
\label{fig:modes}
\end{figure}

\emph{Basis size.} The number of modes needed depends on what is asked of the infidelity. Deciding whether a design reaches $\mathcal I\le10^{-4}$ needs $\mathcal I_{\rm H}$ accurate to well below $10^{-4}$ in absolute terms, and the 198-function design basis gives that. Among the designs of Table~\ref{tab:dofall}, the largest error of the design basis is $1.6\%$ relative, $7\times10^{-7}$ absolute, for the unlensed $84\,\mu$s design, and $1.5\times10^{-5}$ relative for the lensed $143\,\mu$s design. Converging $\mathcal I_{\rm H}$ itself to $10^{-4}$ relative, as the comparison with the frame PDE requires, takes about two hundred modes for the lensed designs of Fig.~\ref{fig:modes} but two thousand or more for the fast unlensed ones (App.~\ref{app:conv}). We therefore design in the 198-function basis and use the larger bases only for that comparison.

\emph{Agreement with the frame PDE.} The frame PDE, a second discretization with its own errors, agrees with the model in a larger basis to $4\times10^{-4}$ or better for the optimized designs up to $287\,\mu$s compared there, and to $1.8\%$ for the lensed designs from $330\,\mu$s (Table~\ref{tab:verify3d} and Ref.~\cite{zenodo_data}). At the design basis the difference also includes the basis error: up to $7\%$ for the shortest designs, $45$ to $138\,\mu$s, $1.3\%$ for the unlensed designs from $107\,\mu$s and $1.2\times10^{-3}$ for the threshold checks. The thresholds of Table~\ref{tab:headline} are set by frame-PDE values. At the threshold designs, $45$ and $104\,\mu$s, the model differs from these values by $7$ and $3\%$ ($1.7$ and $2.6\times10^{-6}$ absolute), so it places both on the same side of $10^{-4}$.

\emph{Reduced dimensions.} The model also runs on the $x$ axis alone, in the focal plane $xy$ and in the slice $xz$ through the beam axis, with each dropped axis held in the ground state of the static well and the potential evaluated on the slice. For the STAs (not shown), $xz$ tracks $xyz$ and, without lensing, gives the same harmonic-STA thresholds, while $xy$ behaves more like 1D. Scored in the reduced models, the optimized 3D designs rise to $10^{-4}$ or above, by up to four orders of magnitude with lensing and a few times without (Table~\ref{tab:dims}). The designs were not optimized in the reduced models, so this comparison shows what a reduced model misses about a given move, not how short a move it would find. We therefore design and score in 3D.

\squeezetable
\begin{table}[t]
\caption{Optimized 3D designs, frozen and scored in the Hagedorn model restricted to fewer dimensions: $\mathcal I_{\rm H}$ at the design basis and time mesh ($N_y=1$ when $y$ is dropped). All designs are at $D=7\,\mu$m except the lensed $76\,\mu$s design, at $D=3\,\mu$m.}
\label{tab:dims}
\begin{ruledtabular}
\begin{tabular}{lcccc}
design & $xyz$ & $xz$ & $xy$ & $x$\\
\hline
lensed, $143\,\mu$s & $1.2\times10^{-5}$ & $9.4\times10^{-3}$ & $0.21$ & $0.18$\\
lensed, $239\,\mu$s & $7.3\times10^{-6}$ & $1.5\times10^{-3}$ & $1.5\times10^{-2}$ & $1.6\times10^{-2}$\\
lensed, $287\,\mu$s & $3.7\times10^{-6}$ & $3.2\times10^{-4}$ & $4.1\times10^{-2}$ & $3.1\times10^{-2}$\\
lensed, $76\,\mu$s & $4.4\times10^{-5}$ & $9.2\times10^{-4}$ & $2.1\times10^{-2}$ & $1.7\times10^{-2}$\\
unlensed, $84\,\mu$s & $4.2\times10^{-5}$ & $1.7\times10^{-4}$ & $1.0\times10^{-4}$ & $2.4\times10^{-4}$\\
\end{tabular}
\end{ruledtabular}
\end{table}

\emph{Cost.} The model is also cheap. A simulation at the design basis takes about a second on one CPU thread, against minutes on four threads for the frame PDE (Table~\ref{tab:dof}). Over all runs, the frame PDE uses $400$ to $1800$ times the CPU time of the model (Table~\ref{tab:dofall}). A laboratory-frame grid must span the whole move and resolve the carrier wavelength $2\pi\hbar/|\bm p|$: for the unlensed $84\,\mu$s design a $1024\times60\times60$ grid, ten times the points of the frame grid, agrees with the model to $0.03\%$ but needs an estimated $4$ hours, and a $576\times54\times54$ grid does not resolve the packet.

\emph{Limit of the basis.} A localized basis cannot hold an atom that splits or radiates: although the basis is $L^2$ complete, the cutoff for such states becomes infeasibly high, and other approaches are needed there.

\begin{table}[t]
\caption{Cost of one simulated move, for two optimized designs. CPU time is wall time times the number of threads, on an Apple M5 Pro; the laboratory-grid time is estimated from the time per step. Ratio is to the Hagedorn model. $\mathcal I_{\rm ref}$ is the infidelity in the reference basis $(22,8)$. Table~\ref{tab:dofall} lists all runs and their accuracy.}
\label{tab:dof}
\begin{ruledtabular}
\begin{tabular}{lrrr}
method & unknowns & CPU time & ratio\\
\hline
\multicolumn{4}{l}{unlensed, $84\,\mu$s, $\mathcal I_{\rm ref}=4.26738\times10^{-5}$}\\
Hagedorn model & 198 & $1.2$\,s & 1\\
frame PDE & $3.7\times10^{5}$ & $19$\,min & 970\\
laboratory grid & $3.7\times10^{6}$ & $4$\,h & $12\,000$\\
\hline
\multicolumn{4}{l}{lensed, $143\,\mu$s, $\mathcal I_{\rm ref}=1.23975\times10^{-5}$}\\
Hagedorn model & 198 & $1.4$\,s & 1\\
frame PDE & $3.7\times10^{5}$ & $41$\,min & 1760\\
\end{tabular}
\end{ruledtabular}
\end{table}

\section{Conclusions}
\label{sec:conclusion}
We have modeled the transport of an atom between optical tweezers by expanding its wave function in the Hagedorn wave packets~\cite{hagedorn1998,faou2009,lasser2020,vanicek2025} generated by the variational Gaussian of the trap, which moves, breathes and carries the momentum of the atom. In the frame of this Gaussian the atom stays close to a fixed Gaussian, so a small basis describes the whole move.

The model suits optimal control. It is small: in three dimensions, with the anharmonic traps, the axial motion and the acousto-optic lens, $198$ Hagedorn functions suffice, where a laboratory-frame grid needs millions of points. It is fast and differentiable: a move takes about a second to simulate, and its fidelity is a smooth function of the controls. And it is accurate: at the design basis its infidelity is within $1.6\%$ of the converged value for the designs of Table~\ref{tab:dofall} and within $7\%$ of the frame PDE for the shortest designs, and in a larger basis it agrees with the frame PDE to $4\times10^{-4}$ relative or better for every optimized design up to $287\,\mu$s compared there.

On the benchmark of Cicali et al.~\cite{cicali2024}, the optimized designs reach $\mathcal I\le10^{-4}$ in $51$, $45$ and $104\,\mu$s in 1D, 3D and 3D with lensing, $8.6$ to $12.9$ times shorter than the duration from which the harmonic STA stays below it. Steering the variational Gaussian alone gives a factor of five to six of this, and controlling the higher modes a further factor of about two. Lensing drives motion along the beam axis, which the STAs do not control and which one-dimensional and focal-plane models do not contain; it costs the optimized designs $59\,\mu$s and the harmonic STA $800\,\mu$s.

\emph{Limitations.} The durations are upper bounds, computed at nominal parameters for the trap model of Sec.~\ref{sec:params}, which is paraxial, not calibrated against a device, and has a lens that follows the instantaneous tweezer velocity. A varying sweep rate can also drive resonant intensity modulations in the AOD, as Ref.~\cite{cicali2024} notes for their STA. We have not tested the designs for robustness to calibration errors or noise, nor on hardware. These effects will likely cost part of the speed-up on hardware, so the full factor of about ten should not be expected there. Even a two- to five-fold speed-up over the STAs would substantially shorten rearrangement, which adds a large time overhead to current logical circuits~\cite{thompson2025}.

Testing the designs would also require measuring the motional state after the move, for example by sideband thermometry, beyond the atom survival and qubit coherence reported so far~\cite{bluvstein2022,thompson2025,manetsch2025}. We conclude that designs for fast moves should include the anharmonic, three-dimensional and lensing effects that harmonic and one-dimensional models omit.

\emph{Outlook.} The approach may also apply beyond single atoms. Its decomposition of the state into a moving, breathing packet and a remainder parallels the analysis of nonlinear scattering, in which a solution resolves into a modulated nonlinear bound state and dispersing radiation~\cite{soffer1990}, and the Hagedorn model and the frame PDE could be applied to such problems. For neutral atoms, a nonlinear Schr\"odinger (Gross--Pitaevskii) equation describes condensates moved in time-dependent traps~\cite{castin1996,kagan1996}. Nonlinear bound states induced by resonances of the potential, and their stability~\cite{turner2026resonance,turner2026stability}, are an avenue for modeling such dynamics.

\begin{acknowledgments}
The author thanks Andy Goldschmidt for feedback on the manuscript and the direction of the work. This work was funded by Harmoniqs.
\end{acknowledgments}

\emph{Conflicts of interest.} The author is employed by Harmoniqs, which develops the software used in this work and holds commercial interests in it. The author is an inventor on U.S. provisional patent application No.~64/185,731, ``Systems and methods for fast transport of neutral atoms using optical tweezers,'' which is related to this work.

\emph{AI use disclosure.} The author used an AI coding and writing assistant developed by Harmoniqs (Amicode, versions 0.3--0.4) to write and run code for the simulations, optimization, analysis and figures, and to help outline, draft and edit the text. The author directed this work, reviewed, tested and revised all AI-assisted code and text, checked every design against the frame PDE (Sec.~\ref{sec:verifier}), and is responsible for the content of this article.

\emph{Data availability.} The controls (tweezer position, velocity and amplitude as functions of time) and the infidelities of the designs in this work are openly available at Zenodo~\cite{zenodo_data}. The code used in this work (Hagedorn model, frame-PDE checks, STA baselines and optimization) is not publicly available for commercial reasons. The deposited controls and infidelities allow any design to be re-simulated with an independent solver. Other data are available from the author upon reasonable request.

\onecolumngrid
\appendix
\section{The variational STA}
\label{app:vsta}

This appendix derives the 1D variational STA of Sec.~\ref{sec:gauss} and Fig.~\ref{fig:setup}. It is the variational inverse engineering that Li, Chen and Ruschhaupt~\cite{li2022} developed for condensates in cubic and quartic traps: a Gaussian ansatz in the Lagrangian gives Ermakov-like equations that couple the center and the width, from which the trap trajectory is designed. We apply it to the Gaussian wells of the handoff, where the packet averages are closed form and the two controls, tweezer position and amplitude, can be inverted pointwise for a prescribed center and width. In one dimension Eq.~\eqref{eq:symplectic} gives ${\rm Im}(\bar QP)=1$, and with $\sigma=\sqrt{\hbar/2}\,|Q|$ the packet width, Eq.~\eqref{eq:frame} reduces to the Newton and Ermakov equations of Eq.~\eqref{eq:gauss1d}. These are the equations of Ref.~\cite{li2022} with the trap's force and curvature averaged over the packet. The average $\avg{G}$ is $G$ convolved with $\mathcal N(0,\sigma^2)$ and evaluated at $q$, so $\partial_q\avg{G}=\avg{G'}$. In 1D the potential is that of Eqs.~\eqref{eq:beam0} and~\eqref{eq:slm} on the line $y=z=0$, without lensing ($\kappa=0$). Each well has the form $V_1(x)=-a\,e^{-2(x-x_c)^2/w^2}$, with amplitude, $1/e^2$ radius and center $(a,w,x_c)=(A,w_m,r)$ for the tweezer and $(A_0,w_s,0)$, $(A_0,w_s,D)$ for the static wells. The average of such a well is closed form,
\begin{equation}
\avg{e^{-2(x-x_c)^2/w^2}}=\frac{w}{2\rho}\,e^{-(q-x_c)^2/2\rho^2},\qquad \rho^2=\frac{w^2}{4}+\sigma^2,
\label{eq:gavg}
\end{equation}
so that, with $\eta=(w/2\rho)\,e^{-(q-x_c)^2/2\rho^2}$,
\begin{equation}
\begin{gathered}
\avg{V_1}=-a\,\eta,\qquad \avg{V_1'}=a\,\frac{q-x_c}{\rho^2}\,\eta,\\
\avg{V_1''}=a\,\eta\Big[\frac1{\rho^2}-\frac{(q-x_c)^2}{\rho^4}\Big].
\end{gathered}
\label{eq:gavg-derivs}
\end{equation}
Averaging over the packet thus replaces the well $(a,w)$ by the wider, shallower well $(aw/2\rho,\,2\rho)$, evaluated at the atom.

We prescribe the center $q(t)$ and width $\sigma(t)$ and solve Eq.~\eqref{eq:gauss1d} for $r$ and $A$ at each $t$. Only $q$, $\sigma$ and their second derivatives enter, so nothing is integrated. As in Ref.~\cite{cicali2024}, the move has capture, transport and release stages, $[0,t_1]$, $[t_1,t_2]$ and $[t_2,T]$ with $t_1=T/4$ and $t_2=3T/4$, built from the minimum-jerk ramp $\chi(s)=10s^3-15s^4+6s^5$, whose first and second derivatives vanish at $s=0$ and $1$:
\begin{equation}
\begin{gathered}
q=D\times\begin{cases}0, & t\le t_1,\\ \chi\big(\tfrac{t-t_1}{t_2-t_1}\big), & t_1\le t\le t_2,\\ 1, & t\ge t_2,\end{cases}\\
\sigma=\begin{cases}\sigma_0+(\sigma_1-\sigma_0)\,\chi(t/t_1), & t\le t_1,\\ \sigma_1, & t_1\le t\le t_2,\\ \sigma_1-(\sigma_1-\sigma_0)\,\chi\big(\tfrac{t-t_2}{T-t_2}\big), & t\ge t_2 .\end{cases}
\end{gathered}
\label{eq:vsta-prescr}
\end{equation}
Here $\sigma_0$ and $\sigma_1$ are the stationary widths, $\sigma^4=\hbar^2/4m\avg{V''}$, of a static well alone and with the tweezer on it ($r=0$) at the capture amplitude $A^{\rm cr}$. This amplitude is the $A_{\rm mt}^{\max,\rm cr}$ of Ref.~\cite{cicali2024} and is the one free parameter.

Moving the terms of the static wells $V_{\rm SLM}$ of Eq.~\eqref{eq:slm} to the left-hand side, Eq.~\eqref{eq:gauss1d} asks the tweezer for an averaged gradient $f$ and curvature $k$,
\begin{equation}
f=-m\ddot q-\avg{V_{\rm SLM}'},\qquad k=\frac{\hbar^2}{4m\sigma^4}-\frac{m\ddot\sigma}{\sigma}-\avg{V_{\rm SLM}''},
\label{eq:vsta-F}
\end{equation}
both known from the prescription. The wells overlap during capture and release, but the average is linear in $V$, so each well contributes its own closed-form term, Eq.~\eqref{eq:gavg-derivs}. With $u=q-r$ the offset of the atom from the tweezer [Fig.~\ref{fig:setup}(d)], the tweezer's terms must match them,
\begin{equation}
A\,\frac{u\,\eta_m}{\rho^2}=f,\qquad A\,\eta_m\Big(\frac1{\rho^2}-\frac{u^2}{\rho^4}\Big)=k ,
\label{eq:vsta-balance}
\end{equation}
with $\rho=(w_m^2/4+\sigma^2)^{1/2}$ and $\eta_m=(w_m/2\rho)\,e^{-u^2/2\rho^2}$. The ratio of the two conditions gives a quadratic in $u$, $\zeta u^2+\rho^2u-\zeta\rho^2=0$ with $\zeta=f/k$. We take the root with $|u|<\rho$, which puts the tweezer on the atom when no force is needed and gives $A>0$ when $k>0$:
\begin{equation}
\begin{gathered}
u=\frac{2\zeta\rho^2}{\rho^2+\sqrt{\rho^4+4\zeta^2\rho^2}},\\
A=\frac{k}{\eta_m\,(1/\rho^2-u^2/\rho^4)},\qquad r=q-u .
\end{gathered}
\label{eq:vsta-A}
\end{equation}
A design is feasible if $k>0$ and $A\le A_{\max}$ for $0<t<T$. A larger $A^{\rm cr}$ narrows $\sigma_1$ and raises the peak of $A(t)$; we fix $A^{\rm cr}$ by bisection so that the peak equals $A_{\max}$. The harmonic STA is fixed the same way ($A^{\rm cr}=0.613\,A_{\max}$ at every $T$).

\emph{Boundary conditions.} At $t=0$ and $T$ the packet is at rest at a well center with $\sigma=\sigma_0$, so $f=k=0$ (up to the far well's exponentially small tail) and $A=0$. During capture and release $f=0$, so $u=0$ and $r=q$: the tweezer sits on the atom and only its amplitude changes, and the controls meet Eq.~\eqref{eq:bcs}. At the end of capture $A=A^{\rm cr}$, and since the ramps join with continuous second derivatives, $r$ and $A$ are continuous.

These controls satisfy Eq.~\eqref{eq:gauss1d} exactly, so the Gaussian retraces $q$ and $\sigma$ and ends in the destination's variational ground state, with infidelity below $10^{-11}$ in a Gaussian-only run ($\mathcal K=\{0\}$ in Eq.~\eqref{eq:model}). The variational STA thus lands the Gaussian, not the atom; the physical infidelity is carried by the higher modes of Sec.~\ref{sec:sch}.

\section{Numerical checks}
\label{app:conv}

This appendix gives the numerics of the Hagedorn model and the frame PDE, and the checks behind the quoted infidelities. Table~\ref{tab:checks} summarizes them, Table~\ref{tab:verify3d} lists them for the 3D designs discussed in the text, and the data deposit~\cite{zenodo_data} gives every checked design, the 1D checks and the box-edge probabilities.

\begin{table}[b]
\caption{Largest relative change in the infidelity under each refinement, over the designs checked. Model: six designs at the reference basis, five of them in Fig.~\ref{fig:modes} (the sixth is the lensed $287\,\mu$s design). Frame PDE, 3D: the designs with both runs, not all of them plotted in Fig.~\ref{fig:headline}; the grid row covers the designs below $10^{-4}$ with both grids, including some not plotted, without one at $114\,\mu$s (see text), and the $24\%$ is at $\mathcal I_{\rm PDE}\le5.2\times10^{-6}$, at most $6\times10^{-7}$ absolute. Frame PDE, 1D: the designs of Table~\ref{tab:headline} and Fig.~\ref{fig:headline}(a). Per-design values: Table~\ref{tab:verify3d} and Ref.~\cite{zenodo_data}.}
\label{tab:checks}
\begin{ruledtabular}
\begin{tabular}{llcc}
& refinement & designs & largest change\\
\hline
model & basis $(20,7)$ to $(22,8)$ & $6$ & $2.1\times10^{-4}$\\
& time step halved & $6$ & $1.6\times10^{-5}$\\
& quadrature nodes raised & $6$ & $3.6\times10^{-8}$\\
frame PDE, 3D & time step halved & all & $24\%$\\
& grid $72^3$ to $108^3$ & $62$ & $0.5\%$\\
& box enlarged $1.5\times$ & $101$ & $1.7\%$\\
frame PDE, 1D & $\Delta t$, $\Delta\xi$ halved; box doubled & $17$ & $0.4\%$\\
\end{tabular}
\end{ruledtabular}
\end{table}
\begin{table*}[t]
\caption{Frame-PDE checks of the 3D designs discussed in the text and of the thresholds of Table~\ref{tab:headline}. $\mathcal I_{\rm PDE}$ is the value at the finest time step; the other columns give its relative change. Time step: from the previous of two or three levels. Grid: on a $108^3$ grid. Box: in a $1.5\times$ box. Model: the difference from the Hagedorn model. Basis: design, $(10,3)$ at the design time step; large, $(16,5)$ or larger at half of it. Grouped rows give the range of $\mathcal I_{\rm PDE}$ and the largest change among the designs checked. --: not run. All designs: Ref.~\cite{zenodo_data}.}
\label{tab:verify3d}
\begin{ruledtabular}
\begin{tabular}{lcccccc}
design & $\mathcal I_{\rm PDE}$ & time step & grid & box & model & basis\\
\hline
\multicolumn{7}{l}{$D=7\,\mu$m, unlensed}\\
$45\,\mu$s & $2.37\times10^{-5}$ & $3.6\times10^{-3}$ & $8\times10^{-6}$ & $9.7\times10^{-5}$ & $7\times10^{-2}$ & design\\
$46\,\mu$s & $2.29\times10^{-5}$ & $5.2\times10^{-3}$ & $5\times10^{-6}$ & $2.4\times10^{-5}$ & $3\times10^{-3}$ & design\\
$71\,\mu$s & $3.93\times10^{-5}$ & $2.4\times10^{-3}$ & $1.4\times10^{-6}$ & $6.4\times10^{-5}$ & $5\times10^{-2}$ & design\\
$84\,\mu$s & $4.27\times10^{-5}$ & $1.6\times10^{-4}$ & $5\times10^{-7}$ & $1.6\times10^{-6}$ & $9\times10^{-5}$ & large\\
$96\,\mu$s & $7.46\times10^{-5}$ & $1.0\times10^{-4}$ & $1\times10^{-7}$ & $3.0\times10^{-6}$ & $1\times10^{-5}$ & large\\
$107\,\mu$s & $2.78\times10^{-5}$ & $3.7\times10^{-3}$ & $8\times10^{-8}$ & $7\times10^{-7}$ & $7\times10^{-4}$ & design\\
$129$--$555\,\mu$s ($11$ others) & $3.9\times10^{-7}$--$5.1\times10^{-5}$ & ${\le}1.2\times10^{-1}$ & ${\le}1\times10^{-6}$ & ${\le}5\times10^{-6}$ & ${\le}1.3\times10^{-2}$ & design\\
\multicolumn{7}{l}{$D=7\,\mu$m, lensed}\\
$104\,\mu$s & $8.12\times10^{-5}$ & $1.6\times10^{-3}$ & $1.3\times10^{-6}$ & $2.1\times10^{-5}$ & $3\times10^{-2}$ & design\\
$138\,\mu$s & $7.4\times10^{-5}$ & $1.9\times10^{-3}$ & $2.0\times10^{-8}$ & $1.1\times10^{-7}$ & $1.1\times10^{-3}$ & design\\
$143\,\mu$s & $1.24\times10^{-5}$ & $1.7\times10^{-4}$ & $9\times10^{-8}$ & $1.4\times10^{-7}$ & $4\times10^{-5}$ & large\\
$152$--$227\,\mu$s ($9$ others) & $9.6\times10^{-6}$--$7.4\times10^{-5}$ & ${\le}2.6\times10^{-3}$ & ${\le}2\times10^{-7}$ & ${\le}1.3\times10^{-6}$ & ${\le}4\times10^{-4}$ & large\\
$239\,\mu$s & $7.27\times10^{-6}$ & $4\times10^{-5}$ & $6\times10^{-7}$ & $1.4\times10^{-6}$ & $5\times10^{-6}$ & large\\
$287\,\mu$s & $3.74\times10^{-6}$ & $2.8\times10^{-4}$ & $1.3\times10^{-6}$ & -- & $1.0\times10^{-4}$ & large\\
$330$--$1333\,\mu$s ($11$ others) & $2.1\times10^{-8}$--$5.0\times10^{-5}$ & ${\le}5.4\times10^{-2}$ & -- & -- & ${\le}1.8\times10^{-2}$ & large\\
\multicolumn{7}{l}{$D=3\,\mu$m, lensed}\\
$76\,\mu$s & $4.43\times10^{-5}$ & $8\times10^{-5}$ & $1\times10^{-8}$ & $1.2\times10^{-7}$ & $4\times10^{-5}$ & large\\
$80\,\mu$s & $3.29\times10^{-5}$ & $1.6\times10^{-4}$ & $3\times10^{-8}$ & $1.7\times10^{-7}$ & $9\times10^{-5}$ & large\\
\multicolumn{7}{l}{$D=7\,\mu$m, thresholds of Table~\ref{tab:headline} and first-reach durations ($442$, $931\,\mu$s) of the harmonic STA (STA designs from 1D)}\\
harmonic STA, $442\,\mu$s & $6.63\times10^{-5}$ & $3.6\times10^{-4}$ & -- & -- & $2\times10^{-5}$ & design\\
harmonic STA, $537\,\mu$s & $4.03\times10^{-5}$ & $1.4\times10^{-3}$ & -- & -- & $5\times10^{-4}$ & design\\
harmonic STA, lensed, $931\,\mu$s & $3.59\times10^{-6}$ & $8.5\times10^{-4}$ & -- & -- & $4\times10^{-4}$ & design\\
harmonic STA, lensed, $1337\,\mu$s & $9.84\times10^{-5}$ & $5.5\times10^{-5}$ & -- & -- & $6\times10^{-5}$ & design\\
variational STA, $478\,\mu$s & $2.37\times10^{-5}$ & $8.6\times10^{-4}$ & $5\times10^{-7}$ & $2.5\times10^{-7}$ & $3\times10^{-4}$ & design\\
variational STA, lensed, $1337\,\mu$s & $7.41\times10^{-5}$ & $9\times10^{-5}$ & -- & -- & $6\times10^{-5}$ & design\\
first-mode inverse, $107\,\mu$s & $2.32\times10^{-5}$ & $1.1\times10^{-3}$ & -- & -- & $1.2\times10^{-3}$ & design\\
first-mode inverse, lensed, $214\,\mu$s & $5.04\times10^{-5}$ & $9.8\times10^{-4}$ & $1\times10^{-7}$ & $7\times10^{-7}$ & $8.5\times10^{-4}$ & design\\
\end{tabular}
\end{ruledtabular}
\end{table*}

\begin{table}[b]
\caption{All runs behind Table~\ref{tab:dof}, for the same two designs: unknowns, time steps, relative deviation $\Delta$ from the reference-basis value $\mathcal I_{\rm ref}$ ($\mathcal I_{\rm H}^{{\rm 3D},\kappa}$ or $\mathcal I_{\rm H}^{\rm 3D}$ at $(22,8)$), and wall time after compilation on one thread of an Apple M5 Pro ($^*$: four threads; $\approx$: estimated from the measured time per step on the same grid, for the laboratory rows $1.18$\,s on one thread). Model rows use the design time mesh. No laboratory-frame run was made for the lensed design.}
\label{tab:dofall}
\begin{ruledtabular}
\begin{tabular}{lrrrr}
& unknowns & steps & $\Delta$ & wall\\
\hline
\multicolumn{5}{l}{lensed, $143\,\mu$s, $\mathcal I_{\rm ref}=1.23975\times10^{-5}$}\\
model $(10,3)$ & 198 & 734 & $1.5\times10^{-5}$ & $1.4$\,s\\
model $(16,5)$ & 765 & 734 & $8.8\times10^{-7}$ & $5.3$\,s\\
frame PDE $72^3$ & $3.7\times10^{5}$ & 1468 & $5.5\times10^{-3}$ & $142$\,s$^*$\\
 & & 2936 & $1.3\times10^{-4}$ & $276$\,s$^*$\\
 & & 5872 & $4.8\times10^{-5}$ & $617$\,s$^*$\\
frame PDE $108^3$ & $1.3\times10^{6}$ & 1468 & $5.5\times10^{-3}$ & $468$\,s$^*$\\
\hline
\multicolumn{5}{l}{unlensed, $84\,\mu$s, $\mathcal I_{\rm ref}=4.26738\times10^{-5}$}\\
model $(10,3)$ & 198 & 429 & $1.6\times10^{-2}$ & $1.2$\,s\\
model $(12,3)$ & 273 & 429 & $7.2\times10^{-3}$ & $1.7$\,s\\
model $(14,4)$ & 480 & 429 & $2.0\times10^{-3}$ & $2.0$\,s\\
frame PDE $72^3$ & $3.7\times10^{5}$ & 1716 & $2.5\times10^{-4}$ & $\approx150$\,s$^*$\\
 & & 3432 & $8.9\times10^{-5}$ & $291$\,s$^*$\\
frame PDE $108^3$ & $1.3\times10^{6}$ & 1716 & $2.5\times10^{-4}$ & $\approx550$\,s$^*$\\
lab.\ PDE $1024{\times}60^2$ & $3.7\times10^{6}$ & 6000 & $7.6\times10^{-4}$ & $\approx2$\,h\\
 & & 12000 & $2.9\times10^{-4}$ & $\approx4$\,h\\
\end{tabular}
\end{ruledtabular}
\end{table}

\emph{Hagedorn model.} The Hagedorn coefficients are stepped by the fourth-order commutator-free Magnus scheme of Ref.~\cite{blanes2006} at the two Gauss nodes of each step, with each exponential computed by Lanczos iteration to $10^{-14}$. The Gaussian of Eq.~\eqref{eq:frame} is stepped by RK4 with eight substeps per coefficient step. The averages of Eq.~\eqref{eq:avg}, which also enter $\bar U$ and $W$, use Gauss--Hermite quadrature over $|\varphi_0|^2$ with $8$ nodes per axis, and the matrix elements of $W$ use $N_{xz}+2$ nodes per axis in $x$ and $z$ and $2N_y+2$ in $y$. The reference-basis runs instead use $12$ nodes for the averages and $26\times26\times20$ for $W$. For those six designs, raising the nodes to $16$ and $30\times30\times24$ or halving the time step changes $\mathcal I_{\rm H}$ by at most $1.6\times10^{-5}$ relative. Shrinking the basis from $(22,8)$ to $(20,7)$ changes it by at most $8\times10^{-5}$, except $2.1\times10^{-4}$ for the unlensed $96\,\mu$s design, which converges slowly (Fig.~\ref{fig:modes}).

\emph{Frame PDE in 3D.} $F$ is evaluated against the target transformed by the map of Eq.~\eqref{eq:framemap}, on a $72^3$ grid spanning $\pm11.1$ ground-state widths per axis. A run passes when it meets four criteria:
\begin{itemize}\setlength{\itemsep}{0pt}\setlength{\parsep}{0pt}\setlength{\topsep}{2pt}
\item converged ground states $g_0$ and $g_D$;
\item norm drift below $10^{-10}$;
\item spectral probability, in the outermost wavenumbers of the grid, below $10^{-8}$;
\item in the base box, potential phase per step below $\pi$.
\end{itemize}
Each design is run at two or three time-step levels, $M$, $2M$ and $4M$, with $M$ twice the number of design time steps ($M=1468$ for the $143\,\mu$s design; the STAs and first-mode inverses use their own meshes). Several of these sequences are not yet in the asymptotic second-order regime, so we quote the finest value, with its change from the previous level as its uncertainty, and do not extrapolate. The largest changes, up to $24\%$, occur only in designs with $\mathcal I_{\rm PDE}\le5.2\times10^{-6}$, where they amount to at most $6\times10^{-7}$ absolute, so no design crosses $10^{-4}$.

We also refine the grid to $108^3$ and enlarge the box $1.5$ times. Of the $54$ 3D designs at or below $10^{-4}$ in Fig.~\ref{fig:headline}(b,c), $38$ have a refined-grid or enlarged-box run of their own, including the $45$ and $104\,\mu$s designs. One design, at $114\,\mu$s, changes by $7.4\%$ on the finer grid and is left out of Fig.~\ref{fig:headline}.

Probability that reaches the outermost grid planes has been ejected from the trap and already counts toward $\mathcal I$. We accept an enlarged-box value when its edge probability is below $1\%$ of $\mathcal I$ and enlarging the box changes $\mathcal I_{\rm PDE}$ by less than $1\%$. Across the $101$ designs with both boxes, the $68$ whose base-box edge probability is below $1\%$ of $\mathcal I$ change by at most $0.3\%$, and the others by up to $1.7\%$. For the designs of Table~\ref{tab:verify3d} whose base-box edge probability exceeds $10^{-9}$, enlarging the box changes $\mathcal I_{\rm PDE}$ by at most $1\times10^{-4}$ relative. The shortest designs at $D=7\,\mu$m, at $45$, $46$ and $71\,\mu$s without lensing and $104\,\mu$s with it, are also run in a $2\times$ box and, in the $1.5\times$ box, on a $162^3$ grid; $\mathcal I_{\rm PDE}$ changes by at most $8\times10^{-4}$ relative. Of the other designs of Fig.~\ref{fig:headline}, those at $49\,\mu$s and below whose base-box runs miss the phase or spectral criterion or the edge rule are re-run on a $162^3$ grid, and those at $46\,\mu$s and below also in a $2\times$ box, before they are plotted. Every base-box run passes except the $46\,\mu$s design at its coarser time step; the other check runs that fail, all in enlarged boxes or at coarser time steps, are listed in the deposit. At $45$ and $46\,\mu$s, $162^3$ runs meet all four criteria and change $\mathcal I_{\rm PDE}$ by $2\times10^{-4}$ and $8\times10^{-4}$ relative.

\emph{Frame PDE in 1D.} The 1D runs use $\Delta t=0.01\,\mu$s and $\Delta\xi=0.005\,\mu$m on $\xi\in[-1.6,3.52)\,\mu$m ($1024$ points). For the $17$ checked designs, halving $\Delta t$, halving $\Delta\xi$ and, for the optimized designs, doubling the box change $\mathcal I_{\rm PDE}^{\rm 1D}$ by at most $0.4\%$. The $51\,\mu$s design ejects $1.7\times10^{-5}$ of the atom, which wraps around the periodic box; $\mathcal I_{\rm PDE}^{\rm 1D}$ changes by $4\times10^{-5}$ relative between the base box and a $32\times$ box. A laboratory-frame grid ($\Delta x=0.0025\,\mu$m) gives $3.0892\times10^{-5}$, against $3.0895\times10^{-5}$ in the frame PDE.

\section{Further designs}
\label{app:shortest}

\begin{figure*}[t]
\includegraphics[width=\textwidth]{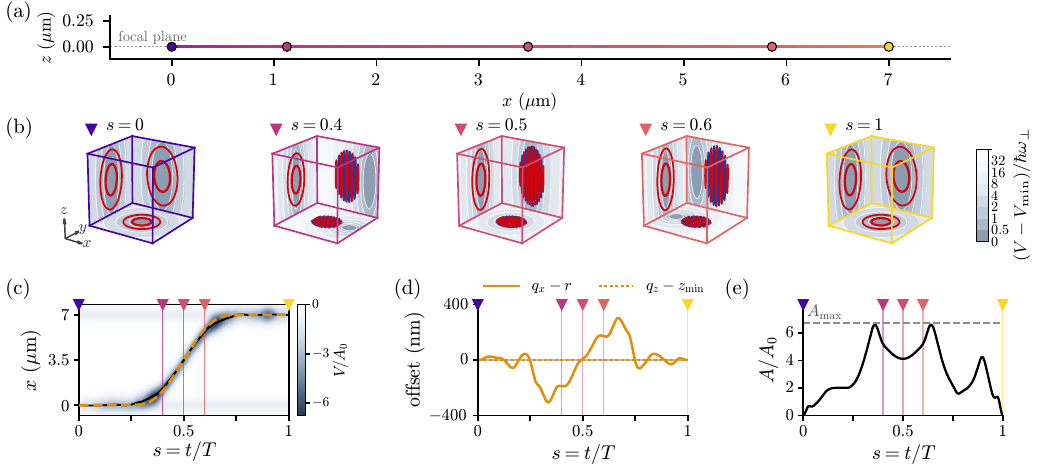}
\caption{An unlensed design: $D=7\,\mu$m in $T=84\,\mu$s, $\mathcal I_{\rm PDE}^{\rm 3D}=4.27\times10^{-5}$. (a)~\ggrad~Path of the atom center in the $x$--$z$ plane, to scale and colored by $s=t/T$, with \gmf{pC}~the times shown in (b). (b)~The atom at those times, as in Fig.~\ref{fig:handoffs}(c). (c)~The potential $V/A_0$ along $x$ through the atom center, with \gl~the tweezer position $r$ and \gl[fO,dash12]~the atom center $q_x$, as in Fig.~\ref{fig:handoffs}(a). (d),~(e)~Offsets and amplitude, as in Fig.~\ref{fig:controls}. \gtime{pC}~The times of (b).}
\label{fig:move28}
\end{figure*}

\begin{figure*}[t]
\includegraphics[width=\textwidth]{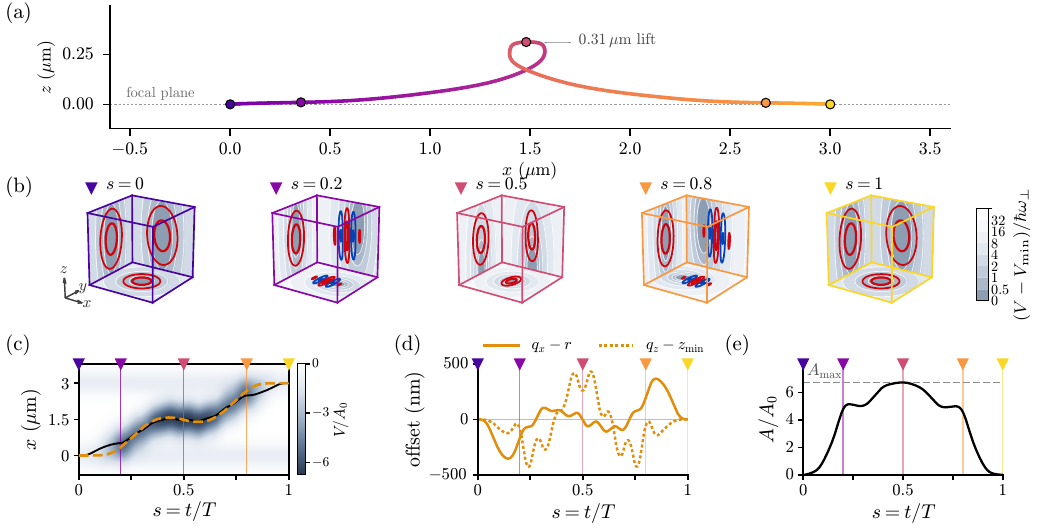}
\caption{As in Fig.~\ref{fig:move28}, for a lensed design at $D=3\,\mu$m: $T=76\,\mu$s, $\mathcal I_{\rm PDE}^{{\rm 3D},\kappa}=4.43\times10^{-5}$; snapshots at $s=0$, $0.2$, $0.5$, $0.8$ and $1$.}
\label{fig:moved3}
\end{figure*}

\begin{figure*}[t]
\includegraphics[width=\textwidth]{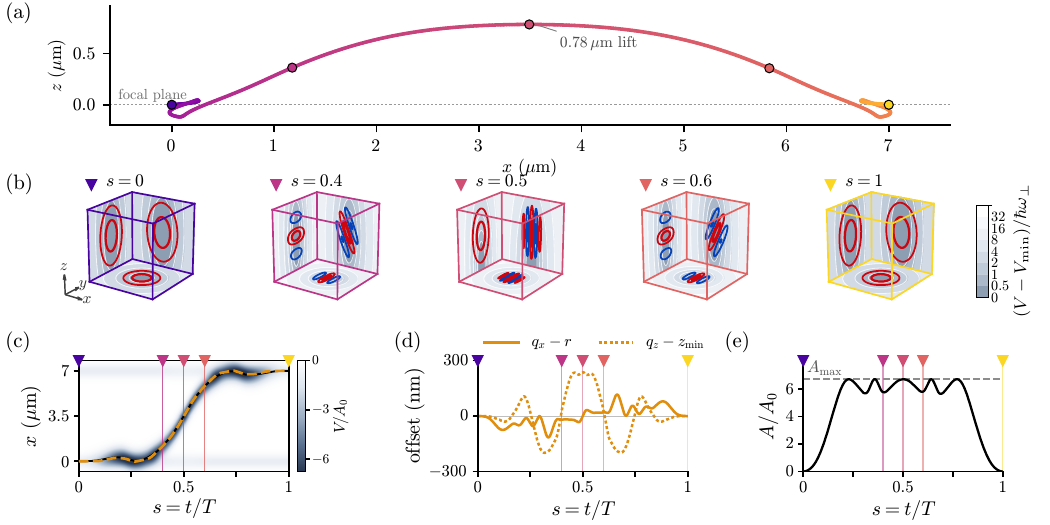}
\caption{As in Fig.~\ref{fig:move28}, for the lensed first-mode inverse: $D=7\,\mu$m in $T=214\,\mu$s, $\mathcal I_{\rm PDE}^{{\rm 3D},\kappa}=5.04\times10^{-5}$.}
\label{fig:movefmi}
\end{figure*}

Figures~\ref{fig:move28}--\ref{fig:movefmi} show three more designs, as in Figs.~\ref{fig:handoffs} and~\ref{fig:controls}, all with $\mathcal I_{\rm PDE}\le10^{-4}$ (Table~\ref{tab:verify3d}): an unlensed move at $D=7\,\mu$m in $84\,\mu$s, a lensed move at $D=3\,\mu$m in $76\,\mu$s, and the shortest lensed first-mode inverse, in $214\,\mu$s. In the unlensed design the atom stays in the focal plane and the packet does not tilt. The tweezer of the first-mode inverse leads and trails the atom by at most $120$\,nm.

\clearpage
\printbibliography
\end{document}